\documentclass[12pt,prd,aps,nofootinbib,superscriptaddress]{revtex4-2}

\usepackage{amsmath,amssymb}
\usepackage{graphicx}
\usepackage{orcidlink}

\DeclareMathOperator{\sign}{sign}
\DeclareMathOperator{\tr}{tr}

\usepackage{hyperref}
\hypersetup{
    colorlinks=true,
    allcolors=blue,
    linktocpage=true,
    pdfhighlight=/N
}

\begin{document}

\title{Phenomenology of \texorpdfstring{$R^2$}{R2} gravity with nonminimal Higgs coupling}

\author{Yuri Shtanov\,\orcidlink{0000-0002-4891-7059}}
\affiliation{Bogolyubov Institute for Theoretical Physics,  Metrologichna St.~14-b, Kyiv 03143, Ukraine} %
\affiliation{Astronomical Observatory, Taras Shevchenko National University of Kyiv,
Observatorna St.~3, Kyiv 04053, Ukraine}%
\author{Yurii Sheiko}
\affiliation{Department of Physics, Taras Shevchenko National University of Kyiv, Academician Glushkov Ave.~3, Kyiv 03022, Ukraine} %

\begin{abstract}
We investigate the phenomenology of $R^2$ gravity with a nonminimal coupling between the Higgs field and the scalar curvature. We show that the scalaron--Higgs mixing arising in this model modifies the interactions of both scalar fields with matter and can substantially enhance the effective scalaron couplings even for small mixing angles. A distinctive feature of the present model, compared with conventional Higgs-portal scalar models, is the vanishing of the linear scalaron coupling to massive matter at specific mixing angles, $\theta \approx 4 \times 10^{-17}$ for elementary fermions and $\theta \approx 1.4 \times 10^{-16}$ for nucleons. We derive approximate bounds on the model parameters from Higgs-boson measurements at the Large Hadron Collider, searches for light scalars in rare decays of $K$ and $B$ mesons, fifth-force experiments, and stellar cooling. If the scalaron constitutes all of the dark matter in the Universe, its decays give rise to further constraints from X-ray and soft $\gamma$-ray searches for dark-matter decay, observations of the diffuse extragalactic $\gamma$-ray background, the temperature of the intergalactic medium inferred from Lyman-$\alpha$ data, the cosmic microwave background, and the 511~keV emission line from the Galactic Centre. Combining these different sources of information, we delineate the parameter space allowed by current observations. In particular, we find that, in the scalaron dark-matter scenario, the scalaron mass and the scalaron--Higgs mixing angle are subject to substantial joint restrictions. 
\end{abstract}

\maketitle

\newpage

\tableofcontents


\section{Introduction}

Modified $f(R)$ gravity has attracted considerable interest, primarily because of its role in inflationary cosmology \cite{Starobinsky:1980te, Vilenkin:1985md} (see also Refs.~\cite{Sotiriou:2008rp, DeFelice:2010aj, Nojiri:2010wj}). Another motivation is that it can provide a dark-matter candidate without introducing new fundamental fields beyond those associated with the gravitational sector \cite{Capozziello:2006uv, Nojiri:2008nt, Cembranos:2008gj, Cembranos:2015svp, Corda:2011aa, Katsuragawa:2016yir, Katsuragawa:2017wge, Yadav:2018llv, Parbin:2020bpp, KumarSharma:2022qdf, Shtanov:2021uif, Shtanov:2022xew, Shtanov:2024nmf, Shtanov:2025nue, Shtanov:2026qqx}.

The simplest realisation of this idea is $R^2$ gravity, whose Lagrangian, in addition to the standard Einstein–Hilbert term, contains only a quadratic term in the scalar curvature, which is scale invariant at the classical level. A natural extension is to include the scale-invariant nonminimal coupling $\Phi^\dagger\Phi R$ between the Higgs doublet $\Phi$ and the scalar curvature. The motivation for considering both terms together is not merely phenomenological. As argued in \cite{Calmet:2016fsr}, both operators, $\Phi^\dagger\Phi R$ and $R^2$, are expected to be generated when general relativity is coupled to the Standard Model of particle physics. The resulting scalaron--Higgs model has been studied extensively in the context of inflation \cite{Wang:2017fuy, Ema:2017rqn, Gundhi:2018wyz, Ema:2019fdd}, but it also offers a possible framework for scalaron dark matter. 

Importantly, the simultaneous presence of the $R^2$ term and the nonminimal Higgs coupling leads to physical effects that differ quantitatively from those obtained when either interaction is considered separately. The $R^2$ term introduces an additional scalar degree of freedom, the scalaron, which mixes with the Higgs field through the nonminimal coupling $\xi\Phi^\dagger\Phi R$. A proper assessment of this framework therefore requires a systematic analysis of scalaron--Higgs mixing and its observational consequences. This model was recently studied in Ref.~\cite{GuptaChoudhury:2025uje}; however, several important effects associated with scalaron--Higgs mixing were not fully taken into account. The present work provides a comprehensive investigation of these aspects and their phenomenological implications.

The physical scalar states are mixtures of the original Higgs and scalaron fields, with a mixing angle determined by $\xi$ and the other parameters of the model. This mixing modifies the interactions of both states with matter. As we demonstrate in this paper, the modifications are particularly significant for the scalaron: even a small mixing angle can substantially enhance its effective couplings to fermions and photons. By contrast, the corresponding modifications of the Higgs-boson couplings remain relatively small for small mixing angles. These differences have important observational implications. In particular, the modified scalaron interactions affect the strength of the fifth force and substantially alter the scalaron's decay rates into photons and fermions. The modifications of the Higgs-boson couplings, in turn, can be constrained by collider measurements.

These considerations motivate a systematic analysis of the observational constraints on the model. We use LHC measurements to constrain the modified Higgs-boson couplings, and searches for light scalars in rare decays of $K$ and $B$ mesons together with fifth-force experiments to probe the scalaron interactions. Further bounds arise from astrophysical observations of stellar cooling. If the scalaron constitutes all of the dark matter in the Universe, its decays into photons and electron--positron pairs give rise to additional constraints from X-ray searches and from observations of the diffuse $\gamma$-ray background and cosmic microwave background. By combining these different sources of information, we identify the approximate parameter space allowed by current observations and assess the viability of the scalaron--Higgs model as a dark-matter framework.

The paper is organised as follows. In Sec.~\ref{sec:model}, we introduce the model and discuss its basic properties. In Sec.~\ref{sec:param}, we identify a convenient set of independent parameters for characterising the model, namely, the scalaron mass and the scalaron--Higgs mixing angle. In Sec.~\ref{sec:coup}, we derive the effective interactions of the scalaron and the Higgs boson with the other fields of the Standard Model. In Sec.~\ref{sec:con}, we use experimental and astrophysical data to derive approximate constraints on the model parameters. Finally, Sec.~\ref{sec:summary} summarises our main findings.

\section{The model}
\label{sec:model}

We consider $R^2$ gravity with a nonminimal coupling to the Higgs field of the Standard Model, of the form (in the natural units $\hbar = c = 1$)
\begin{equation} \label{Sg}
L_g = - \frac{M^2}{3} f \left( R, \Phi^\dagger \Phi \right) = - \frac{M^2}{3} \left( 2 \Lambda + R - \frac{R^2}{6 m^2} \right) - \frac{\xi}{3} \left( \Phi^\dagger \Phi - v^2 / 2 \right) R \, ,
\end{equation} 
where $M = \sqrt{3 / 16 \pi G} \approx 2.98 \times 10^{18}\, \text{GeV}$ is a conveniently normalised Planck mass, $\Lambda \approx \left( 3 \times 10^{-33}\,\text{eV} \right)^2$ is the cosmological constant, $\Phi$ is the Higgs doublet, $v \approx 246.22$~GeV is the electroweak symmetry breaking scale, and $\xi$ is a dimensionless coupling. The shift in the nonminimal coupling between the Higgs field and gravity in (\ref{Sg}) is introduced to ensure that the additional term linear in $R$ vanishes in the vacuum, $\Phi^\dagger \Phi = v^2 / 2$.

The matter part of the action takes the usual Standard Model form in the Jordan frame, with the Higgs sector described by the Lagrangian 
\begin{equation}\label{Sh}
L_\text{H} = \left( D_\mu \Phi \right)^\dagger D^\mu \Phi - \lambda \left( \Phi^\dagger \Phi - v^2 / 2 \right)^2 \, .
\end{equation}
Here, $D_\mu$ is the gauge-covariant derivative involving the electroweak SU(2) and U(1) gauge fields, and $\lambda$ is the Higgs self-coupling constant. 

In scalaron--Higgs inflation models \cite{Wang:2017fuy, Ema:2017rqn, Gundhi:2018wyz}, the parameters satisfy the constraint $\xi^2 / \lambda + 2 M^2 / m^2 \simeq 2 \times 10^{10}$, which is required for successful inflation and yields predictions for the primordial power spectrum consistent with current observations. However, following the proposal of Ref.~\cite{Cembranos:2008gj}, we also consider the possibility that the scalaron constitutes dark matter. This requires allowing the coefficient of the $R^2$ term to be quite large, corresponding to a scalaron mass $m$ in the range between meV and MeV, well below the lower bound $m \gtrsim 10^{-5} M \approx 3 \times 10^{13}$~GeV implied by the inflationary constraint.  Although such a small value of $m$ might appear unnatural, this concern can be reconsidered by expressing the Lagrangian \eqref{Sg} in terms of the dimensionless scalar curvature ${\cal R} = R / (2 \Lambda)$. It then takes the form
\begin{equation}\label{Lg}
L_g = - \frac{2 M^2 \Lambda}{3} \left[ 1 + \left( 1 + \frac{\xi \left( \Phi^\dagger \Phi - v^2 / 2 \right)}{M^2} \right) {\cal R} - \frac{\Lambda}{3 m^2} {\cal R}^2 \right] \, .
\end{equation}
For values of $m$ that are not too small, namely, $m \gg 10^{-33}\,\text{eV}$, the quadratic term in the dimensionless curvature appears with a small dimensionless coefficient. This smallness ultimately reflects the extremely small value of the cosmological constant, which determines the leading term in the curvature expansion of Eq.~\eqref{Sg}. The smallness of both $\Lambda$ and $m$ can be viewed as a naturalness (hierarchy) problem in particle physics. 

To pass from the Jordan frame to the Einstein frame, we first write the gravitational action with Lagrangian \eqref{Sg} in the form
\begin{equation}\label{Sg1}
S_g = - \frac{M^2}{3} \int d^4 x \sqrt{-g}\, \left[ \Omega R - U \left( \Omega, \Phi^\dagger \Phi \right) \right] \, ,
\end{equation}
where $\Omega$ is a new dimensionless scalar field, and the function $U \left( \Omega, \Phi^\dagger \Phi \right)$ is chosen so that variation with respect to $\Omega$ and its substitution into the action returns the original action: 
\begin{align} 
\frac{\partial U \left( \Omega, \Phi^\dagger \Phi \right)}{\partial \Omega} &= R \ \ \Rightarrow \ \  \Omega = \Omega \left( R, \Phi^\dagger \Phi \right) \, , \\
f \left( R, \Phi^\dagger \Phi \right) &= \left[ \Omega R - U \left( \Omega, \Phi^\dagger \Phi \right) \right]_{\Omega = \Omega \left( R, \Phi^\dagger \Phi \right)} \, . 
\end{align}
Thus, $f \left( R, \Phi^\dagger \Phi \right)$ is the Legendre transform of $U \left( \Omega, \Phi^\dagger \Phi \right)$, and vice versa:
\begin{align} 
\frac{\partial f \left( R, \Phi^\dagger \Phi \right)}{\partial R} &= \Omega \ \ \Rightarrow \ \  R = R \left( \Omega, \Phi^\dagger \Phi \right) \, , \\
U \left( \Omega, \Phi^\dagger \Phi \right) &= \left[ \Omega R - f \left( R, \Phi^\dagger \Phi \right) \right]_{R = R \left( \Omega, \Phi^\dagger \Phi \right)} \, . 
\end{align}

As a next step, we perform a conformal transformation in \eqref{Sg1},
\begin{equation} 
g_{\mu\nu} \to \Omega^{-1} g_{\mu\nu} \, , \qquad \Omega = e^{\phi / M} \, ,
\end{equation}
where $\phi$ is a new scalar field, the scalaron. The theory with Lagrangian (\ref{Sg}) then takes the form of Einstein gravity coupled to the scalaron:
\begin{equation} \label{Sgn}
L_g = - \frac{M^2}{3} R + \frac12 \left( \partial \phi \right)^2 - \frac12  m^2 M^2 \left[ 1 - e^{- \phi / M} \left( 1 + \frac{\xi \left(\Phi^\dagger \Phi - v^2 / 2 \right) }{M^2} \right) \right]^2 - \frac23 \Lambda M^2 e^{- 2 \phi / M} \, .
\end{equation}
In what follows, we neglect the small cosmological constant by setting $\Lambda = 0$. The vacuum of the theory is then located at $\phi = 0$ and $\Phi^\dagger \Phi = v^2 / 2$.

We denote by $L_\text{SM} \left( e^{- \phi / M} g_{\mu\nu}, \Psi \right)$ the Standard Model Lagrangian in the Einstein frame, where $\Psi$ collectively denotes all Standard Model fields other than the metric. Choosing the unitary gauge and expanding $\Phi^\dagger \Phi \equiv h^2 / 2$ around the vacuum, $h = v + \chi$, we obtain the following Lagrangian, retaining the interaction terms linear in $\phi / M$:
\begin{align}\label{L-new}
L = - \frac{M^2}{3} R + \frac12 \left( \partial \phi \right)^2 - \frac12 m^2 \left( \phi - \frac{\xi v}{M} \chi \right)^2 + L_\text{SM} \left( g_{\mu \nu}, \Psi \right) - \frac{\xi^2 m^2}{8 M^2} \chi^3 \left( 4 v + \chi \right)  \nonumber \\ {}+ \frac{\phi}{2 M}  \xi m^2 \chi^2 \left[ 1 + \frac{\xi \left( 2 v + \chi \right)^2}{2 M^2} \right] + \frac{\phi}{2 M} T^\mu{}_\mu \left( g_{\mu \nu}, \Psi \right) \, .
\end{align}
 Here, $T^\mu{}_\mu \left( g_{\mu \nu}, \Psi \right)$ denotes the trace of the energy--momentum tensor derived from the Lagrangian $L_\text{SM} \left( g_{\mu \nu}, \Psi \right)$. Since the energy--momentum tensor vanishes in the Standard Model vacuum, the last term describes the scalaron's interaction with the SM fields, while the quadratic term involving $\phi$ and $\chi$ exhibits the mixing between the scalaron and the Higgs field.

The last term in the first line of Eq.~\eqref{L-new} merely modifies the Higgs self-interaction potential. The resulting potential is
\begin{equation} \label{lambda}
V_\text{int} ( \chi) = \frac{\lambda_\text{eff}}{4}  \chi^3 \left( 4 v + \chi \right) \, , \qquad \lambda_\text{eff} = \lambda + \frac{\xi^2 m^2}{2 M^2} \, . 
\end{equation}

In the formal limit $m \to \infty$, the quadratic part of the scalaron--Higgs potential in Eq.~\eqref{L-new} enforces the constraint $\phi = \xi v \chi / M$. The quadratic part of the Higgs Lagrangian then takes the form
\begin{equation} \label{L2-lim}
L_\chi^{(2)} = \frac12 \left[ 1 + \left( \xi v / M \right)^2 \right] \left( \partial \chi \right)^2 - \lambda v^2 \chi^2 \, .
\end{equation}
This result exhibits the rescaling of the Higgs kinetic term in a theory with a nonminimal coupling but without an $R^2$ term \cite{Atkins:2012yn}. We analyse the limit $m \to \infty$ more rigorously in Sec.~\ref{sec:LHC}.

For the effective dynamics of the scalaron coupled to on-shell matter fields (i.e., when the equations of motion for the matter fields, including the Higgs field, are satisfied, while the scalaron itself remains off shell), the trace of the energy--momentum tensor can be expressed in a form analogous to that derived in Ref.~\cite{Shtanov:2024nmf}. To zeroth order in $\phi$, we obtain
\begin{equation}
T^\mu{}_\mu = - \frac12 \Box h^2 - \lambda v^2 \left( h^2 - v^2 \right) - \frac{\xi^2 m^2}{2 M^2} h^2 \left( h^2 - v^2 \right)  + \left( T^\mu{}_\mu \right)_\text{anom} \, ,
\end{equation}
where $\left( T^\mu{}_\mu \right)_\text{anom}$ describes the quantum anomalous part.  Using the decomposition $h = v + \chi$, we obtain
\begin{equation} \label{trace}
T^\mu{}_\mu = - \frac12 \Box \left( 2 v \chi + \chi^2 \right) - \lambda v^2 \chi \left( 2 v + \chi \right) - \frac{\xi^2 m^2}{2 M^2} \chi \left( 2 v + \chi \right) \left( v + \chi \right)^2 + \left( T^\mu{}_\mu \right)_\text{anom} \, .
\end{equation}
Substituting this expression into Eq.~\eqref{L-new}, we find that, with matter on shell, the non-derivative scalaron--Higgs mixing term $\phi \chi$ and the trilinear interaction term $\phi \chi^2$ enter only in the combination $\phi \left( 2 v \chi + \chi^2 \right) / (2 M)$, with the common coefficient
\begin{equation} \label{onshell-coef}
\xi m^2 \left( 1 - \frac{\xi v^2}{2 M^2} \right) - \lambda v^2 \, .
\end{equation}
A similar result, obtained by neglecting the term $\xi v^2 / (2 M^2)$ in the parentheses, was derived in Ref.~\cite{GuptaChoudhury:2025uje} off shell in the Einstein frame for all fields, without imposing the equations of motion for either the metric or the matter fields. The $\Box$ term in \eqref{trace}, present in the interaction \eqref{L-new}, integrated by parts, gives an additional derivative coupling $- \Box \phi \left( 2 v \chi + \chi^2 \right) / (4 M)$. Cosmological evolution of the scalaron in this model was also studied in detail in Ref.~\cite{GuptaChoudhury:2025uje}, and will not be the subject of this paper.

Returning to the Lagrangian \eqref{L-new}, we diagonalise the scalaron--Higgs mass matrix
\begin{equation} \label{M-matrix}
{\cal M} = \begin{pmatrix}  m_\chi^2 + x^2 m^2 & - x m^2 \\ - x m^2 & m^2 \end{pmatrix} = m^2 \begin{pmatrix}  \dfrac{m_\chi^2}{m^2} + x^2 & - x \\ - x & 1 \end{pmatrix}\, ,
\end{equation}
where $m_\chi = \sqrt{2 \lambda} v$ and $ x = \xi v / M$.  This is done by an orthogonal transformation with the matrix
\begin{equation} \label{theta}
Q = \begin{pmatrix}  \cos \theta & \sin \theta \\ - \sin \theta & \cos \theta \end{pmatrix} \, , \qquad \tan 2 \theta = \frac{2 x}{m_\chi^2 / m^2 + x^2 - 1} \, ,
\end{equation}
so that $Q^{-1} {\cal M} Q$ becomes diagonal with eigenvalues
\begin{align} \label{mpm}
m_\pm^2 &= \frac{m^2}{2} \left( \frac{m_\chi^2}{m^2} + x^2 + 1 \pm \sqrt{\left( \frac{m_\chi^2}{m^2} + x^2 - 1 \right)^2 + 4 x^2} \right) \nonumber \\
&= \frac{m^2}{2} \left( \frac{m_\chi^2}{m^2} + x^2 + 1 \pm \sqrt{\left( \frac{m_\chi^2}{m^2} + x^2 + 1 \right)^2 - \frac{4 m_\chi^2}{m^2} } \right) \, .
\end{align} 

The mass eigenstates are identified with the physical Higgs field $\phi_\text{H}$, of mass $m_\text{H}$, and the scalaron $\phi_\text{s}$, of mass $m_\text{s}$. We choose the mixing convention such that, in the limit $\theta \to 0$ (equivalently, $x \to 0$), the mass eigenstates reduce continuously to $\chi$ and $\phi$, respectively:
\begin{align} \label{first}
\phi_\text{H} &= \chi \cos \theta - \phi \sin \theta  \, , \quad &\chi &= \phi_\text{H} \cos \theta + \phi_\text{s} \sin \theta \,, \\
\phi_\text{s} &= \chi \sin \theta + \phi \cos \theta  \, , \quad &\phi &= - \phi_\text{H} \sin \theta + \phi_\text{s} \cos \theta \, . \label{second}
\end{align}
Thus, $m_\text{H} = m_+$ and $m_\text{s} = m_-$ for $m < m_\chi$, whereas $m_\text{H} = m_-$ and $m_\text{s} = m_+$ for $m > m_\chi$. The mixing angle can then be expressed in a form that covers both cases:
\begin{equation} 
\sin 2 \theta = \frac{2 x \sign \left( m_\chi - m \right)}{\sqrt{\left( m_\chi^2 / m^2 + x^2 - 1 \right)^2 + 4 x^2}} \, , \quad \cos 2 \theta = \frac{\left( m_\chi^2 / m^2 + x^2 - 1 \right) \sign \left( m_\chi - m \right) }{\sqrt{\left( m_\chi^2 / m^2 + x^2 - 1 \right)^2 + 4 x^2}} \, .
\end{equation}

To linear order in $\chi$ and $\phi$, all massive matter fields couple exclusively to the following linear combination of these scalar fields, in the same way as they couple to the Higgs field in the Standard Model, as follows from the interaction structure in Eq.~\eqref{L-new}:
\begin{align} \label{phys}
\chi - \frac{v}{2M} \phi &= \phi_\text{H} \cos \theta + \phi_\text{s} \sin \theta + \frac{v}{2M} \left( \phi_\text{H} \sin \theta - \phi_\text{s} \cos \theta \right) \nonumber \\
&= \phi_\text{H} \left( \cos \theta + \frac{v}{2M} \sin \theta \right) + \phi_\text{s} \left( \sin \theta - \frac{v}{2M} \cos \theta \right) \, .
\end{align} 
The same linear combination arises when transforming all matter fields, including the Higgs field, to the Einstein frame, as in our previous papers \cite{Shtanov:2021uif, Shtanov:2022xew}.

According to Eq.~\eqref{phys}, at the linear level, the Higgs boson $\phi_\text{H}$ in our model enters all interactions in the same way as the Higgs boson in the SM, but multiplied by the factor\footnote{This factor coincides with the one obtained in Eq.~(4.13) of Ref.~\cite{GuptaChoudhury:2025uje} under the assumptions $m \ll m_\chi$ and $x m / m_\chi \ll 1$ adopted in that paper. Our expression \eqref{kappa}, however, is valid for arbitrary values of the model parameters.}
\begin{equation} \label{kappa}
\kappa_\text{H} = \cos \theta + \frac{v}{2M} \sin \theta \, . 
\end{equation}
Similarly, relative to the minimally coupled case ($\xi = 0$), the fundamental linear couplings of the scalaron $\phi_\text{s}$ to matter fields are rescaled by the factor
\begin{equation}
\label{kappa-s}
\kappa_\text{s} = \cos \theta - \frac{2M}{v}\sin \theta \, .
\end{equation}
In particular, the scalaron--fermion Yukawa interaction is given by
\begin{equation} 
\label{psicoup-m}
{\cal{L}}_{\phi_\text{s} \bar \psi \psi} = \frac{m_\psi}{2M} \kappa_\text{s} \phi_\text{s}\, \bar \psi  \psi \, .
\end{equation}

While the factor \eqref{kappa} remains close to unity for small mixing angles $\theta$, the factor \eqref{kappa-s} can vary widely with $\theta$ because of the huge ratio $2 M / v \approx 2.4 \times 10^{16}$. In particular, it vanishes at $\tan \theta = v / (2 M) \approx 4 \times 10^{-17}$ and becomes very large even for small values of $\theta$. This can substantially affect scalaron interactions in the model \eqref{Sg} with nonminimal coupling $\xi$.

\section{Convenient parameters}
\label{sec:param}

The fundamental parameters of the model are $m$, $m_\chi \equiv \sqrt{2 \lambda} v$, and $\xi$. For $\xi \ne 0$, however, $m$ and $m_\chi$ no longer coincide with the physical particle masses, which are instead given by the more complicated expressions in Eq.~\eqref{mpm}. It is more convenient to work with observable parameters, which we take to be the Higgs boson mass $m_\text{H}$, the scalaron mass $m_\text{s}$, and the mixing angle $\theta$. The two sets of parameters can be expressed in terms of one another. The Higgs boson mass is experimentally determined to be $m_\text{H} \approx 125.13 \pm 0.11$~GeV \cite{ParticleDataGroup:2026mpi}.

The mixing angle can be expressed in terms of other parameters as follows (we exclude the degenerate case $m = m_\chi$, for which the two mass eigenvalues coincide at $\theta = 0$):
\begin{align} 
\cos 2 \theta &= \frac{m_\text{H}^2 + m_\text{s}^2 - 2 m^2}{m_\text{H}^2 - m_\text{s}^2} \, , \qquad 
\sin 2 \theta = \frac{2 x m^2}{m_\text{H}^2 - m_\text{s}^2} \, , \\[2pt] 
\cos\theta &= \sqrt{\frac{m_\text{H}^2-m^2}{m_\text{H}^2-m_\text{s}^2}} \, , \qquad 
\sin\theta = \sign \left[ x \left( m_\text{H} - m_\text{s} \right) \right] \, \sqrt{\frac{m^2-m_\text{s}^2}{m_\text{H}^2-m_\text{s}^2}} \, ,
\end{align}
where, we remember, $x = \xi v / M$. From the invariant trace and determinant of the mass matrix, we have
\begin{equation} 
\tr {\cal M} = m_\text{H}^2 + m_\text{s}^2 = m_\chi^2 + \left( x^2 + 1 \right) m^2  \, , \qquad 
\left( \det {\cal M} \right)^{1/2} = m_\text{H} m_\text{s} = m_\chi m \, .
\end{equation}

Using these relations, we can express the parameters in the Lagrangian of the model, Eqs.~\eqref{Sg} and \eqref{Sh}, in terms of the new parameters:
\begin{equation} \label{m2}
m^2 = m_\text{s}^2 \cos^2 \theta + m_\text{H}^2 \sin^2 \theta \, , 
\end{equation}
\begin{equation}
m_\chi^2 \equiv 2 \lambda v^2 = \frac{m_\text{H}^2 m_\text{s}^2}{m^2} = \frac{m_\text{H}^2 m_\text{s}^2}{m_\text{s}^2 \cos^2 \theta + m_\text{H}^2 \sin^2 \theta} \, ,
\end{equation}
\begin{equation} \label{x}
x \equiv \frac{\xi v}{M} = \frac{ \left( m_\text{H}^2 - m_\text{s}^2 \right) \sin \theta \cos \theta}{m_\text{s}^2 \cos^2 \theta + m_\text{H}^2 \sin^2 \theta} = \frac{ \left( m_\text{H}^2 - m_\text{s}^2 \right) \tan \theta}{m_\text{s}^2  + m_\text{H}^2 \tan^2 \theta} \, . 
\end{equation}

For fixed values of $m_\text{H}$ and $m_\text{s}$, the parameter $m$ varies with $\theta$ between $m_\text{H}$ and $m_\text{s}$. Meanwhile, $x$ is bounded by
\begin{equation} \label{xcon}
| x | \leq \frac{\left| m_\text{H}^2 - m_\text{s}^2 \right|}{2 m_\text{H} m_\text{s}} \, ,
\end{equation}
with the extrema attained at $\tan \theta = \pm m_\text{s}/m_\text{H}$. Note that the sign of $\xi$ and the sign of $\sin \theta$ coincide for a light scalaron ($m_\text{s} < m_\text{H}$) but are opposite for a heavy scalaron ($m_\text{s} > m_\text{H}$).

As discussed in the previous section, the scalaron $\phi_\text{s}$ decouples from the matter fields at linear order when $\kappa_\text{s} = 0$. This occurs at $\tan \theta = v / (2 M) \approx 4 \times 10^{-17}$ [see Eq.~\eqref{kappa-s}]. Using Eq.~\eqref{x}, we find that this condition corresponds to
\begin{equation} \label{xi-crit}
\xi = \frac{ m_\text{H}^2 - m_\text{s}^2 }{2 \left[ m_\text{s}^2  + m_\text{H}^2 \left(v / 2 M\right)^2 \right] } \, .
\end{equation}
In the limit $m_\text{s} \to \infty$, the value of $\xi$ in Eq.~\eqref{xi-crit} approaches the conformal coupling $\xi_\text{c} = -1/2$ as defined in Eq.~\eqref{Sg}. 
In the general case, we are not aware of any symmetry associated with the value \eqref{xi-crit}. The decoupling can, however, be understood in terms of the effective description of Sec.~\ref{sec:model}, in which the matter fields are on shell. Apart from the anomalous part, the scalaron then interacts with matter, to linear order in $\phi$, only through the combination $\phi \left( 2 v \chi + \chi^2 \right) / (2 M)$, which appears with the non-derivative coefficient \eqref{onshell-coef} and in the derivative coupling $- \Box \phi \left( 2 v \chi + \chi^2 \right) / (4 M)$. For a scalaron on its mass shell, $\Box \phi_\text{s} = - m_\text{s}^2 \phi_\text{s}$, the derivative coupling adds $m_\text{s}^2 / 2$ to the coefficient \eqref{onshell-coef}. The total coefficient vanishes when
\begin{equation} \label{decoup}
\xi m^2 \left( 1 - \frac{\xi v^2}{2 M^2} \right) - \lambda v^2 = - \frac{m_\text{s}^2}{2} \, .
\end{equation}
Using Eqs.~\eqref{m2}--\eqref{x}, one can verify that this condition is equivalent to $\kappa_\text{s} = 0$. Thus, the scalaron decouples when its non-derivative and derivative couplings cancel each other on its mass shell.

The effective self-coupling given by Eq.~\eqref{lambda} reads
\begin{equation}
\lambda_\text{eff} = \lambda + \frac{\xi^2 m^2}{2 M^2} = \frac{m_\chi^2 + x^2 m^2}{2 v^2}  = \frac{ m_\text{H}^2 \cos^2 \theta + m_\text{s}^2 \sin^2 \theta}{2 v^2} = \lambda_\text{SM} \cos^2 \theta +  \frac{m_\text{s}^2 }{2 v^2} \sin^2 \theta  \, ,
\end{equation}
where $\lambda_\text{SM} \equiv m_\text{H}^2 / (2 v^2)$ is the Standard Model value. For a light scalaron, $m_\text{s} < m_\text{H}$, its perturbative treatment is ensured. For a heavy scalaron, $m_\text{s} > m_\text{H}$, it requires the condition
\begin{equation} \label{lambda-4}
m_\text{s}^2 \sin^2 \theta \ll 2 v^2 \, .
\end{equation}

The effective coefficient of the Higgs trilinear self-coupling $\lambda_3 v \phi_\text{H}^3$ receives contributions from Eq.~\eqref{L-new} and from the terms of second and third order in $\phi$ in the scalaron potential of Eq.~\eqref{Sgn}, which cannot be neglected for $m_\text{s} \gg m_\text{H}$. The derivative coupling $- \phi \left( \partial \chi \right)^2 / (2 M)$ contained in the last term of Eq.~\eqref{L-new} also contributes to the cubic Higgs vertex. For on-shell Higgs bosons, it is equivalent to a trilinear potential term that adds $- \left( v / 2 M \right) \sin \theta \cos^2 \theta$ to the ratio $\lambda_3 / \lambda_\text{SM}$, where $\lambda_\text{SM}$ is the Standard Model value. Using Eqs.~\eqref{first}, \eqref{second}, and \eqref{m2}--\eqref{x}, and including this contribution, we find
\begin{equation} \label{kappa-L}
\kappa_\lambda \equiv \frac{\lambda_3}{\lambda_\text{SM}} = \cos^3 \theta + \frac{v}{M} \sin \theta \left( 1 + \frac12 \cos^2 \theta \right) \approx \cos^3 \theta \, .
\end{equation}
The terms proportional to $m_\text{s}^2$ cancel, so that this ratio does not depend on the scalaron mass. The approximation holds provided that $\cos \theta$ is not too close to zero, owing to the extreme smallness of the ratio $v / M \approx 8 \times 10^{-17}$.

\section{Trace anomaly and effective scalaron couplings}
\label{sec:coup}

\subsection{Effective scalaron--photon coupling}
\label{sec:photon}

The trace of the energy--momentum tensor in Eq.~\eqref{L-new} receives an anomalous contribution, to which the scalar field $\phi$ couples. This gives rise to an anomalous interaction between $\phi$ and the electromagnetic field of the form (see Ref.~\cite{Shtanov:2026qqx} for details):
\begin{equation}\label{fff-an}
{\cal L}^\text{an}_{\phi \gamma \gamma} = \frac{\alpha}{16 \pi} F_\text{an} \frac{\phi}{M} F_{\mu\nu} F^{\mu\nu} \, ,
\end{equation}
where $\alpha = e^2 / ( \hbar c) \approx 1/137$ is the fine-structure constant and $F_\text{an} = 11/3$ is the trace-anomaly coefficient in the Standard Model. Through the mixing in Eq.~\eqref{second}, the scalaron $\phi_\text{s}$ inherits this anomalous coupling to photons, with an additional factor of $\cos \theta$.

In addition to the anomalous contribution, there is a purely diagrammatic contribution to the effective interaction of $\phi_\text{s}$ with the electromagnetic field. These two contributions combine to give the total effective interaction \cite{Shtanov:2026qqx}. By virtue of the mixing relations \eqref{first} and \eqref{second}, the diagrammatic contribution is multiplied by the factor $\kappa_\text{s}$ defined in Eq.~\eqref{kappa-s}, whereas the anomalous contribution carries the factor $\cos \theta$. The resulting effective interaction, which governs the decay of $\phi_\text{s}$ into two photons, generalises the result of Ref.~\cite{Shtanov:2026qqx} to the case $\theta \ne 0$:
\begin{align}\label{fff}
{\cal L}_{\phi_\text{s} \gamma \gamma} &= \frac{\alpha}{16 \pi} \left[ \kappa_\text{s}\, F \left( m_\text{s} \right) + \cos \theta\, F_\text{an} \right] \frac{\phi_\text{s}}{M} F_{\mu\nu} F^{\mu\nu} \nonumber \\ &= \cos \theta \frac{\alpha}{16 \pi} \left[ F \left( m_\text{s} \right) + F_\text{an} \right] \frac{\phi_\text{s}}{M} F_{\mu\nu} F^{\mu\nu} - \sin \theta \frac{\alpha}{8 \pi} F \left( m_\text{s} \right) \frac{\phi_\text{s}}{v} F_{\mu\nu} F^{\mu\nu} \, . 
\end{align} 
The form factor $F \left( m_\text{s} \right)$ is given by \cite{Shifman:1979eb, Marciano:2011gm, Shtanov:2026qqx}
\begin{equation}\label{F}
F \left( m_\text{s} \right) = F_\text{\tiny W} \left( z_\text{\tiny W} \right) + \sum_\psi Q_\psi^2 F_\text{\tiny F} \left( z_\psi \right) \, ,
\end{equation}
where the sum runs over all fermion fields, including the colour multiplicity of quarks, $Q_\psi$ denotes the electric charge of the fermion in units of the positron charge, and $z_i = 4 m_i^2 / m_\text{s}^2$. The functions $F_\text{\tiny F}(z)$ and $F_\text{\tiny W}(z)$ are defined as
\begin{align}
F_\text{\tiny F} (z) &= - 2 z \left[ 1 + (1 - z) g (z) \right] \, ,\\[2pt]
F_\text{\tiny W} (z) &= 2 + 3 z + 3 z (2 - z) g (z) \, ,
\end{align}
with
\begin{equation}
g (z) =
\begin{cases}
\arcsin^2 z^{-1/2}\, , &\text{for} \ z \geq 1\, , \\[5pt]
\dfrac14 \left( \pi + \mathrm{i} \ln
\dfrac{1 + \sqrt{1-z}}{1 - \sqrt{1-z}} \right)^2 ,
&\text{for} \ z < 1 \, .
\end{cases}
\end{equation}

The last term in Eq.~\eqref{fff} can become large and dominate even for small mixing angles because of the large hierarchy between $M$ and $v$. This can greatly enhance the scalaron decay rate into two photons, thereby constraining the mixing angle in scenarios where the scalaron constitutes dark matter in the Universe.

The total width of the scalaron decay into two photons, calculated using the effective coupling \eqref{fff}, is equal to
\begin{equation}\label{Gamma}
\Gamma_{\phi_\text{s}\, \to\, 2 \gamma} = \frac{\alpha^2 m_\text{s}^3}{2^{10} \pi^3 M^2} \left| \kappa_\text{s}\, F \left( m_\text{s} \right) + \cos \theta\, F_\text{an} \right|^2 \, .
\end{equation}

Equation \eqref{F} treats all quarks as free particles, which is justified only for $m_\text{s}$ well above the hadronic scale. For a light scalaron, the $u$, $d$, and $s$ quarks must be replaced by hadronic degrees of freedom, while the heavy quarks also contribute through the scalar coupling to gluons that they induce \cite{Leutwyler:1989tn, Fradette:2018hhl, Feruglio:2025xvc}. The form factor $F$ is the two-photon matrix element of the classical part of the trace of the energy--momentum tensor, which is the same as for the Higgs boson. We can therefore use the result obtained for a light Higgs boson to leading order in chiral perturbation theory \cite{Leutwyler:1989tn, Feruglio:2025xvc}, which, in our notation and for $m_\text{s}$ below the two-pion threshold, reads
\begin{equation} \label{Fhad}
F_\text{had} \left( m_\text{s} \right) = \frac{11}{9} + \sum_{\psi = e, \mu} F_\text{\tiny F} \left( z_\psi \right) + \frac19 \sum_{P = \pi, K} \left( \frac{11}{2} + \frac{m_\text{s}^2}{m_P^2} \right) z_P \left[ 1 - z_P\, g \left( z_P \right) \right] \, .
\end{equation}
Here, the constant $11/9$ is the total contribution of the heavy particles, namely, the $W$ boson ($F_\text{\tiny W} \to 7$), the $\tau$ lepton, and the $c$, $b$, and $t$ quarks, including the coupling to gluons that these quarks induce. The last sum contains two terms, one for the charged pion loop and one for the charged kaon loop. In the limit $m_\text{s} \ll 2 m_e$, one has $F_\text{had} \to - 50/27 \approx - 1.85$ \cite{Fradette:2018hhl}, instead of the value $- 11/3 \approx - 3.67$ that follows from Eq.~\eqref{F}. The anomalous coefficient must be matched to the same low-energy theory. Since the matrix element of the total trace of the energy--momentum tensor between the vacuum and a two-photon state vanishes in the limit of zero momentum transfer \cite{Leutwyler:1989tn}, we have, up to corrections of order $m_\text{s}^2 / m_\pi^2$,
\begin{equation} \label{Fan-had}
F_\text{an}^\text{had} = \frac{50}{27} \, ,
\end{equation}
so that the coupling of an unmixed scalaron ($\theta = 0$) to photons still vanishes as $m_\text{s} \to 0$. For a light scalaron, we therefore replace $F \to F_\text{had}$ and $F_\text{an} \to F_\text{an}^\text{had}$ in Eq.~\eqref{fff} and in all subsequent expressions. When mixing dominates, this reduces the decay rate into two photons by a factor of about four compared with the free-quark expression.

 \subsection{Effective scalaron--nucleon coupling}

The effective coupling between the scalaron and a nucleon is complicated by the composite nature of the nucleon. Consider the Standard Model Higgs field $\chi$. The effective Higgs--nucleon coupling is commonly parametrised in terms of either a dimensionless coupling $g_{\chi NN}$ or a scalar nucleon form factor $f_N$:
\begin{equation}
\mathcal{L}_{\chi NN} = - g_{\chi NN}\, \chi \,\bar N N = -\frac{m_N}{v}\,f_N\, \chi \,\bar N N \, ,
\end{equation}
so that
\begin{equation}
f_N = \frac{v}{m_N}\,g_{\chi NN} \approx 2.62 \times 10^2\, g_{\chi NN} \, .
\end{equation}

The scalar nucleon form factor is defined through the nucleon matrix element
\begin{equation}
\langle N | \sum_q m_q\,\bar q q | N \rangle = f_N \,m_N\,\bar u_N u_N,
\end{equation}
where the sum includes the effective contributions of the heavy quarks $c$, $b$, and $t$, obtained by integrating them out. Using the commonly adopted value \cite{Cheng:2012qr, Cheng:2014opa} $g_{\chi NN} \approx 1.14\times10^{-3}$, we obtain
\begin{equation}
f_N \approx 0.30 \, .
\end{equation}

The effective scalar coupling to nucleons in our model arises from both the direct coupling of the Higgs field $\chi$ to fermions and the coupling of the scalar field $\phi$ to the trace of the energy--momentum tensor, given by the last term in the Lagrangian \eqref{L-new}. The resulting effective scalar--nucleon interaction therefore takes the form
\begin{equation}
\mathcal{L}_{SNN} = \left( \frac{\phi}{2 M} - f_N \frac{\chi}{v} \right) m_N \,\bar N N \, .
\end{equation}
The fields $\chi$ and $\phi$ mix according to Eqs.~\eqref{first} and \eqref{second}. Consequently, the scalaron ($\phi_\text{s}$) component of the effective scalar--nucleon interaction is described by
\begin{equation}
\mathcal{L}_{\phi_\text{s} NN} = \left( \cos \theta - \frac{2 M}{v} f_N \sin \theta \right) \frac{\phi_\text{s}}{2 M} m_N \,\bar N N \, .
\end{equation}
Thus, the factor $\kappa_\text{s}$ defined in Eq.~\eqref{kappa-s} is modified for nucleons by replacing the fermionic coupling with the effective nucleon coupling
\begin{equation} \label{kappa-N}
\kappa_N = \cos \theta - \frac{2 M}{v} f_N \sin \theta \, .
\end{equation}
This factor determines the strength of the scalaron-mediated Yukawa interaction between nuclei.  The resulting potential between two nucleons takes the form
\begin{equation} \label{VNN}
{V}_{NN}(r) = V_{\text{Newt}} (r) \left(1+ \alpha_N e^{- r / \lambda_\text{s}} \right)\, ,
\end{equation}
where $\alpha_N = \kappa_N^2 / 3$, $\lambda_\text{s} = 1/m_\text{s}$ is the scalaron Compton wavelength, and $V_{\text{Newt}} (r) = - {G m_N^2} / {r}$ is the Newtonian gravitational potential.

Note that the value of $f_N$ differs slightly between neutrons and protons. Moreover, the scalaron--electron coupling is governed by the factor $\kappa_\text{s}$ defined in Eq.~\eqref{kappa-s}, which differs from the nucleon coupling factor $\kappa_N$. Consequently, scalaron-mediated interactions of massive matter violate the weak equivalence principle.

The effective scalaron--nucleon coupling vanishes, in this approximation, at the mixing angle satisfying
\begin{equation} \label{theta-N}
\tan \theta = \frac{v}{2 M f_N} \approx 1.4 \times 10^{-16} \, .
\end{equation}
This feature provides a qualitative distinction between the present model and conventional Higgs-portal scalar models \cite{Alekhin:2015byh}.

\section{Constraints on the model parameters}
\label{sec:con}

In this section, we derive theoretical and observational constraints on the two free parameters of our model, $m_\text{s}$ and $\theta$. We are particularly interested in the scenario in which the light scalaron constitutes all of the dark matter \cite{Cembranos:2008gj, Cembranos:2015svp, Katsuragawa:2016yir, Shtanov:2021uif}, in which case some of the observational constraints depend on this assumption.

\subsection{Naturalness constraints}

The Yukawa couplings of the scalaron $\phi_\text{s}$ to fermions, given by Eq.~\eqref{psicoup-m}, are rescaled by the factor $\kappa_\text{s}$ defined in Eq.~\eqref{kappa-s}. Requiring the theory to satisfy the naturalness criterion therefore imposes a constraint on this factor. Indeed, quantum loop corrections to the scalaron mass squared are of the order
\begin{equation}
\left| \Delta m_\text{s}^2 \right| \simeq N_\psi \frac{y_{\text{s}\psi}^2}{8 \pi^2} m_\psi^2 \, ,
\end{equation}
where $y_{\text{s}\psi}$ is the Yukawa coupling of the scalaron to a fermion of mass $m_\psi$, and $N_\psi$ is its number of colours ($N_\psi = 3$ for quarks). Since $y_{\text{s}\psi} = \kappa_\text{s} m_\psi / (2 M)$, requiring $\left| \Delta m_\text{s}^2 \right| \ll m_\text{s}^2$ yields the constraint
\begin{equation} \label{kappa-s-lim}
\kappa_\text{s}^2 \ll \frac{32 \pi^2 M^2 m_\text{s}^2}{N_\psi m_\psi^4} \, .
\end{equation}
Assuming that the second term in Eq.~\eqref{kappa-s} dominates, we obtain the constraint
\begin{equation} \label{natur}
\sin^2 \theta \ll \frac{8 \pi^2 v^2 m_\text{s}^2}{N_\psi m_\psi^4} \, .
\end{equation}
For the top-quark contribution, with $m_\psi \approx 173$~GeV, this yields
\begin{equation} \label{ntop}
\left| \sin \theta \right| \ll 0.42 \times 10^{-4} \frac{m_\text{s}}{\text{MeV}} \, .
\end{equation}

The Yukawa coupling itself satisfies
\begin{equation}
\left| y_{\text{s}\psi} \right| = \frac{m_\psi}{2 M} \left| \kappa_\text{s} \right| \lesssim \frac{m_\psi}{2 M} \frac{2 M}{v} \left| \sin \theta \right| = \frac{m_\psi}{v} \left| \sin \theta \right| = y_{\psi} \left| \sin \theta \right| \, ,
\end{equation}
where $y_{\psi}$ is the Yukawa coupling of the fermion $\psi$ to the Higgs field in the Standard Model. Thus, the scalaron--fermion Yukawa couplings remain small, ensuring the applicability of perturbation theory.

For a heavy scalaron, $m_\text{s} > m_\text{H}$, the self-coupling $\lambda_\text{eff}$ in Eq.~\eqref{lambda} can be treated perturbatively only under the condition \eqref{lambda-4}: $m_\text{s}^2 \sin^2 \theta \ll 2 v^2$. 

\begin{figure}[htp!]
\centering
\includegraphics[width=.9\textwidth,trim={0pt 1pt 0pt 0pt}, clip]{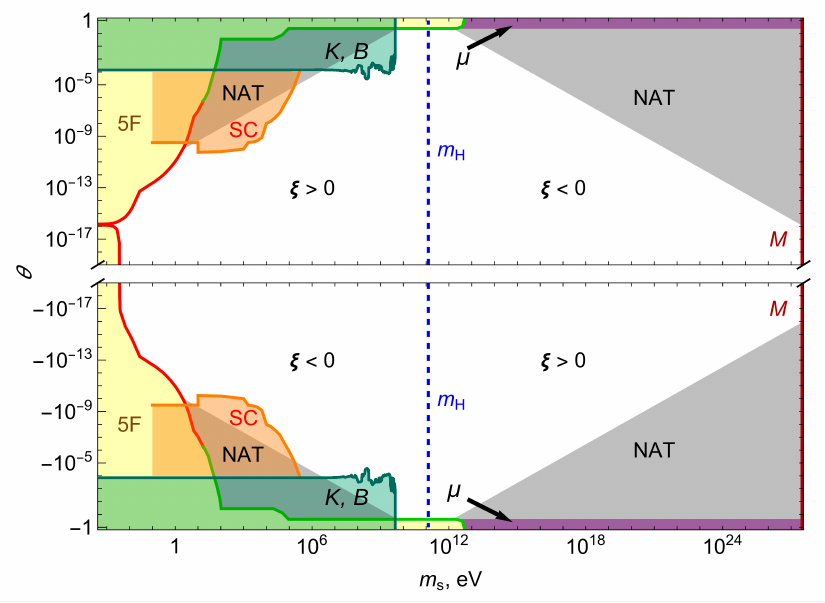}
\caption{Cosmology-independent constraints in the $(m_\text{s}, \theta)$ plane. Yellow (5F): fifth-force searches, with the red and green contours derived from Refs.~\cite{Lee:2020zjt, Chen:2014oda} and \cite{Murata:2014nra}, respectively (see Sec.~\ref{sec:fifth}). Magenta ($\mu$): Higgs signal strength (see Sec.~\ref{sec:LHC}). Teal ($K$, $B$): searches for light scalars in $K$- and $B$-meson decays, at 90\% or 95\% confidence level (see Sec.~\ref{sec:LHC}). Orange (SC): stellar cooling \cite{Yamamoto:2023zlu, Fradette:2018hhl}. Grey (NAT): regions disfavoured by the naturalness conditions \eqref{kappa-s-lim} at small and \eqref{lambda-4} at large scalaron masses. The Higgs-boson mass $m_\text{H}$ and the Planck mass $M$ are also marked. }
\label{fig:indep}
\end{figure}

The parameter regions disfavoured by the naturalness constraints are shown in grey in Fig.~\ref{fig:indep}; these correspond to violations of Eqs. \eqref{kappa-s-lim} and \eqref{lambda-4} with the original $\ll$ inequalities promoted to $\leq$ bounds.

\subsection{LHC constraints}
\label{sec:LHC}

In Ref.~\cite{Atkins:2012yn}, an upper bound on the parameter $\xi$ was derived for the theory \eqref{Sg} without the $R^2$ term, using measurements of the Higgs production and decay cross sections. In this case, the Higgs-field kinetic term is rescaled as in Eq.~\eqref{L2-lim}, leading to a corresponding rescaling of the couplings of the canonically normalised Higgs field. This affects the signal strength $\mu = \sigma / \sigma_\text{SM}$, defined as the ratio of the cross section in the modified theory to that in the minimally coupled Standard Model. Using the ATLAS and CMS data available at the time and taking $\mu = 1.07 \pm 0.18$, the authors obtained the bound $|\xi| < 7.8 \times 10^{15}$, with $\xi$ defined as in Eq.~\eqref{Sg}.

In our model, the kinetic term of $\chi$ remains canonical in Eq.~\eqref{L-new}. However, the field $\chi$ mixes with $\phi$ to form the observed Higgs boson $\phi_\text{H}$ according to Eqs.~\eqref{first} and \eqref{second}, and enters the Lagrangian \eqref{L-new} nontrivially. As a result, the couplings of $\phi_\text{H}$ are rescaled by the factor $\kappa_\text{H}$ defined in Eq.~\eqref{kappa}. Here, we neglect the additional decay $\phi_\text{H} \to \phi_\text{s} \phi_\text{s}$, which is open for a light scalaron. At tree level and for $m_\text{s} \ll m_\text{H}$, its width is $m_\text{H}^3 \sin^4 \theta / (32 \pi v^2)$ to leading order in $\theta$, i.e., about 0.5~MeV for $|\sin \theta| = 0.2$. Taking it into account would only reduce the signal strength and thus strengthen the bound on $\theta$.  Since $\mu = \kappa_\text{H}^2$, the experimental constraints on $\mu$ can be used to constrain the mixing angle. Specifically, given the current experimental constraint $\mu = 1.01 \pm 0.03$ \cite{Heo:2024cif}, the upper bound on $\mu = \kappa_\text{H}^2$ is automatically satisfied because $v / (2 M) \approx 4 \times 10^{-17}$, whereas the lower bound at 95\% confidence level, $\mu > 0.95$, implies
\begin{equation} \label{hc}
\cos^2 \theta \gtrsim 0.95 \quad \Rightarrow \quad \left| \sin \theta \right| \lesssim 0.22 \, ,
\end{equation}
yielding a constraint that, although not particularly restrictive, is independent of the scalaron mass and requires no additional assumptions. We show this constraint in Fig.~\ref{fig:indep}. 

Moreover, under this constraint, the experimental bound $-0.71 < \kappa_\lambda < 6.1$ \cite{CMS:2026nuu} on the Higgs trilinear self-coupling, where $\kappa_\lambda = \lambda_3 / \lambda_\text{SM}$, is satisfied for all scalaron masses, since $\kappa_\lambda \approx \cos^3 \theta$ in our model [see Eq.~\eqref{kappa-L}], and therefore places no further restriction.

For $m_\text{s} \lesssim 4.7$~GeV, much stronger constraints follow from rare decays of $K$ and $B$ mesons, in which a light scalar mixed with the Higgs boson is produced through the loop-induced transitions $s \to d \phi_\text{s}$ and $b \to s \phi_\text{s}$ \cite{Winkler:2018qyg}. For $|\theta| \gg v / (2M) \approx 4 \times 10^{-17}$, the coupling in Eq.~\eqref{psicoup-m} reduces to $m_\psi \kappa_\text{s} / (2M) \approx - (m_\psi / v) \sin \theta$, so that the limits obtained for a Higgs-portal scalar apply directly to the scalaron.

For $m_\text{s} \ll m_K$, the predicted branching ratio, calculated with the normalisation of Ref.~\cite{NA62:2025upx}, is $\text{BR} \left( K^+ \to \pi^+ \phi_\text{s} \right) \approx 1.4 \times 10^{-3} \sin^2 \theta$. The NA62 upper limit of about $3 \times 10^{-11}$ on the branching ratio of $K^+ \to \pi^+ + \text{invisible}$ \cite{NA62:2025upx}, which improves on the earlier E949 result \cite{BNL-E949:2009dza}, therefore excludes $|\theta| \gtrsim 1.5 \times 10^{-4}$ for all masses below a few MeV, where the scalaron escapes detection and the limit does not depend on $m_\text{s}$. This search remains the most restrictive over most of the mass range up to $m_\text{s} \approx 0.2$~GeV.

At larger masses, we use the published exclusion contours, except for Ref.~\cite{CMS:2026zui}, whose branching-ratio limits we convert to limits on $\theta$. Searches for displaced decays of scalars produced in kaon decays \cite{Gorbunov:2021ccu, MicroBooNE:2025jkl, ICARUS:2024oqb} are the most restrictive up to $m_\text{s} \approx 0.31$~GeV, with the strongest limit, $|\theta| \gtrsim 3 \times 10^{-5}$, at $m_\text{s} \approx 0.27$~GeV (for the PS191 limit \cite{Gorbunov:2021ccu}, we use the contour shown in Ref.~\cite{Belle-II:2023ueh}). The NA62 beam-dump search (Fig.~8 of Ref.~\cite{NA62:2025yzs}), in which scalars are produced both in $B$-meson decays and by proton bremsstrahlung, extends the excluded region to $m_\text{s} \approx 0.41$~GeV, with the lower boundary at $|\theta| \approx (2\text{--}3) \times 10^{-4}$. For heavier scalarons, $B$-meson decays \cite{LHCb:2015nkv, LHCb:2016awg, BaBar:2015jvu, Belle-II:2023ueh, CMS:2021sch, CMS:2026zui} exclude mixing angles above approximately $10^{-4}$--$10^{-3}$, depending on the mass, up to $m_\text{s} \approx 4.7$~GeV (see Fig.~3 of Ref.~\cite{Belle-II:2023ueh}), close to the kinematic threshold $m_B - m_K \approx 4.8$~GeV.

The combined region, labelled $K$, $B$, is shown in teal in Fig.~\ref{fig:indep}, where we ignore two narrow gaps near the $J/\psi$ and $\psi(2S)$ resonances. Like the bound \eqref{hc}, these constraints do not rely on the scalaron being dark matter. The supernova SN1987A probes still smaller mixing angles \cite{Lanfranchi:2020crw}; we do not show this constraint in Fig.~\ref{fig:indep}, since it depends on the modelling of the supernova core.

Our theory approaches the model considered in Ref.~\cite{Atkins:2012yn} in the limit $m \gg m_\chi$, which also implies $m_\text{s} \gg m_\text{H}$. In this limit, Eq.~\eqref{x} yields
\begin{equation}
x \equiv \frac{\xi v}{M} = - \tan \theta \, .
\end{equation}
Combining this relation with constraint \eqref{hc}, we obtain $|x| \lesssim 0.23$, or equivalently, $|\xi| \lesssim 2.7 \times 10^{15}$. This is about three times stronger than the bound obtained in Ref.~\cite{Atkins:2012yn}, which was based on earlier measurements of $\mu$.

In our theory, $\xi$ is related to the physical parameters through Eq.~\eqref{x}. For a light scalaron with $m_\text{s} \ll m_\text{H}$, Eq.~\eqref{xcon} implies an absolute bound $| \xi | m_\text{s} \leq m_\text{H} M / (2 v) \approx 7.6 \times 10^{17}$~GeV. This is of the same order of magnitude as the bound $| \xi | m \lesssim  4.5 \times 10^{17}$~GeV obtained in Ref.~\cite{GuptaChoudhury:2025uje} for the parameter $m$. For a scalaron whose mass is bounded from below by fifth-force experiments \cite{Lee:2020zjt} as $m_\text{s} \gtrsim 3.5$~meV (see also Sec.~\ref{sec:fifth}), this implies the bound $|\xi| \lesssim 2 \times 10^{29}$.

For most of the scalaron masses, the naturalness constraints \eqref{lambda-4} and \eqref{natur}, or equivalently \eqref{ntop} for the top-quark contribution, are more restrictive than the experimental constraint \eqref{hc} derived from Higgs boson measurements. This can be observed in Fig.~\ref{fig:indep}.

\subsection{Fifth-force and stellar-cooling constraints}
\label{sec:fifth}

Fifth-force constraints arise from the nondetection of a Yukawa contribution to the gravitational potential \eqref{VNN}. The corresponding excluded region of the scalaron parameter space is shown in yellow in Fig.~\ref{fig:indep}. The red and green contours represent phenomenological bounds derived from Refs.~\cite{Lee:2020zjt, Chen:2014oda} and \cite{Murata:2014nra}, respectively. The lower branch of the red boundary is an artefact of the transformation from the original parameter space, spanned by $\alpha_N = \kappa_N^2/3$ and $\lambda_\text{s} = 1/m_\text{s}$, to the $(m_\text{s}, \theta)$ parameter space used here. According to Fig.~1 of Ref.~\cite{Murata:2014nra}, for $m_\text{s} \lesssim 10^{-3}$~eV ($\lambda_\text{s} \gtrsim 2 \times 10^{-4}$~m), this bound corresponds to $\alpha_N \lesssim 0.1$. Consequently, throughout the mass range $2 \times 10^{-22}~\text{eV} \lesssim m_\text{s} \lesssim 10^{-3}~\text{eV}$, the allowed parameter space is confined to a narrow region around $\kappa_N = 0$.

Except in a narrow region around $\theta \approx 1.4 \times 10^{-16}$ [see Eq.~\eqref{theta-N}], in the middle of which $\kappa_N$ vanishes, fifth-force experiments \cite{Lee:2020zjt} constrain the scalaron mass from below, yielding $m_\text{s} \gtrsim 3.5$~meV.\footnote{Gravitational-wave observations of binary neutron-star mergers give a much weaker bound, $m_\text{s} \gtrsim 3 \times 10^{-11}$~eV, obtained for pure $R^2$ gravity \cite{Gupta:2026dnd}.}

Even within this narrow region, the scalaron-mediated force cannot vanish for all materials simultaneously, because $f_N$ depends on the nuclear composition and the electrons couple through $\kappa_\text{s}$ rather than $\kappa_N$. Tests of the weak equivalence principle therefore provide additional constraints. For example, the MICROSCOPE experiment limits the relative difference in the free-fall accelerations of titanium and platinum to about $10^{-15}$ \cite{MICROSCOPE:2022doy}. For $m_\text{s} \lesssim 3 \times 10^{-14}$~eV, when the range of the force exceeds the Earth's radius, a simple estimate based on the composition dependence of the light-quark contribution to nuclear masses \cite{Damour:2010rp} shows that the coupling factor of the Earth, $\kappa_\oplus$, must satisfy $|\kappa_\oplus| \lesssim 10^{-12}$. Thus, a very light scalaron is allowed only at the price of extreme fine-tuning of $\theta$.

Stellar cooling constraints on a light scalar boson that interacts with Standard Model particles through mixing with the Higgs boson are derived from electron--nucleus bremsstrahlung and resonant plasma effects in the stellar medium \cite{Yamamoto:2023zlu}. We use the general results of Refs.~\cite{Yamamoto:2023zlu, Fradette:2018hhl} to constrain the parameters $m_\text{s}$ and $\theta$ in our model (see Fig.~\ref{fig:indep}).

\subsection{Constraints from scalaron decays into photons}

So far, we have considered constraints that are independent of the cosmological scenario involving the scalaron. For sufficiently large mixing angles, scalarons can be produced in the early Universe, both in and out of thermal equilibrium, and subsequently decay. This can give rise to additional cosmological constraints on the scalaron mass and mixing angle, as in the case of the minimal Higgs-portal scalar \cite{Fradette:2018hhl}. We leave a detailed investigation of these constraints for future work. Nevertheless, given the similarity of the interactions in the two models for mixing angles $\theta \gg v / ( 2 M) \approx 4 \times 10^{-17}$, we expect the resulting constraints to be similar to those shown in Fig.~1 of Ref.~\cite{Fradette:2018hhl}.

Instead, we consider the scenario in which a sufficiently light scalaron constitutes all of the dark matter in the Universe. The additional constraints discussed below apply specifically to this scenario. As we will see, they also constrain the parameter region covered by the cosmological bounds shown in Fig.~1 of Ref.~\cite{Fradette:2018hhl}.

If a light scalaron constitutes the dark matter, its decay into photons (see Sec.~\ref{sec:photon}) can produce a diffuse emission line. The intensity of this emission must not exceed the observed diffuse photon intensity in the corresponding energy band.

In our previous study \cite{Shtanov:2025nue}, we calculated the cosmological average differential intensity spectrum of photons produced by the decay of scalaron dark matter:
\begin{equation} \label{IE}
I (E) = \frac{I_\text{max}\, E / E_\text{max}}{\sqrt{\Omega_\text{m} \left( E_\text{max}/ E \right)^3 + 1 - \Omega_\text{m}}} \, ,
\end{equation}
where $E_\text{max} = m_\text{s} / 2$ is the maximum photon energy, and
\begin{equation} \label{Imax}
I_\text{max} = \frac{\Gamma_{\phi_\text{s}\, \to \, 2 \gamma}}{2\pi} M^2 H_0 \Omega_\text{s}
\end{equation}
is the intensity at this energy. Here, $\Omega_\text{m}$ is the cosmological matter density parameter, and $\Omega_\text{s}$ is the scalaron contribution to the dark matter density parameter. The total width $\Gamma_{\phi_\text{s}\, \to \, 2 \gamma}$ of the scalaron decay into two photons is given by Eq.~\eqref{Gamma}. 

The predicted photon intensity energy spectrum is bounded from above by the observed diffuse extragalactic $\gamma$-ray background. Consequently, relation \eqref{Imax} yields a rough lower bound on the scalaron lifetime in this process:
\begin{equation} \label{tgg}
\tau_{\phi_\text{s}\, \to\, 2\gamma} = \Gamma_{\phi_\text{s}\, \to\, 2\gamma}^{-1} \gtrsim \frac{M^2 H_0 \Omega_\text{s}}{2\pi I_\text{obs}} \, ,
\end{equation} 
where $I_\text{obs}$ is the observed diffuse photon intensity energy spectrum.

\begin{figure}[htp!]
\begin{center}
\includegraphics[width=.9\textwidth,trim={0pt 1pt 0pt 0pt}, clip]{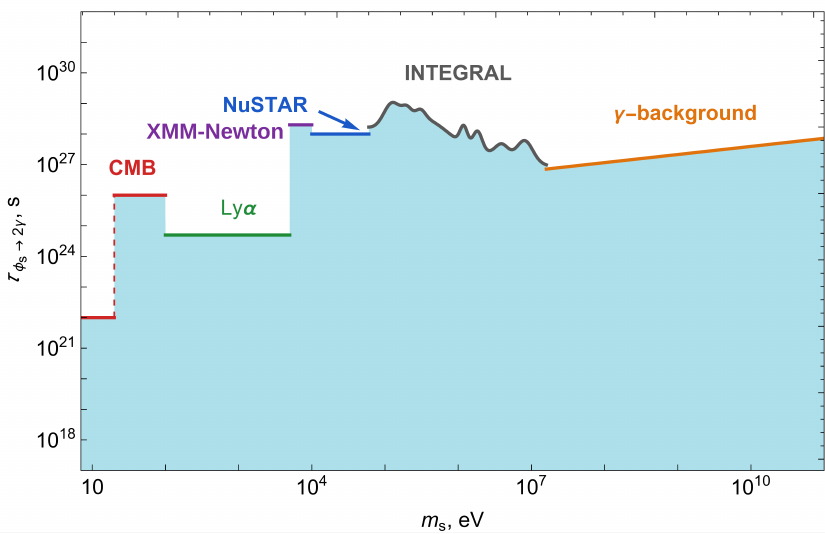} 
\caption{Constraints on the scalaron lifetime, $\tau_{\phi_\text{s}\, \to\, 2\gamma}$. The pale-blue region is excluded. The orange boundary delineates the constraint on the decay $\phi_\text{s} \to 2\gamma$, derived using Eq.~\eqref{tgg} and the data on the diffuse $\gamma$-ray background presented in Ref.~\cite{Ajello:2011zi}. The green line marks the region excluded by constraints on the intergalactic medium (IGM) temperature inferred from Lyman-$\alpha$ observations \cite{Capozzi:2023xie}, while the red boundary represents the constraint derived from cosmic microwave background (CMB) observations in Ref.~\cite{Xu:2024vdn}. The grey line bounds the region excluded by INTEGRAL/SPI observations \cite{Calore:2022pks}. To simplify the analytical treatment without loss of physical insight, we replace the strongly oscillating NuSTAR exclusion curve obtained in Ref.~\cite{Ng:2019gch} and presented in Ref.~\cite{Laha:2020ivk} with a flat reference bound, shown by the blue line. The strongly oscillating XMM-Newton exclusion curve of Ref.~\cite{Foster:2021ngm} is likewise replaced, for $5~\text{keV} \leq m_\text{s} \leq 10~\text{keV}$, with a conservative flat reference bound, $\tau_{\phi_\text{s}\, \to\, 2\gamma} \gtrsim 2 \times 10^{28}$~s, shown by the purple line. Outside the parameter range shown, we impose a lower bound on the scalaron lifetime equal to the age of the Universe. \label{fig:lifetime} }
\end{center}
\end{figure}

In Fig.~\ref{fig:lifetime}, we present the constraints on the scalaron lifetime $\tau_{\phi_\text{s}\, \to\, 2\gamma}$ as a function of its mass. We use the combined data on the diffuse extragalactic $\gamma$-ray background from Ref.~\cite{Ajello:2011zi} to constrain the decay $\phi_\text{s} \to 2\gamma$ using Eq.~\eqref{tgg}. We also include constraints based on Lyman-$\alpha$ observations of the intergalactic medium (IGM) temperature \cite{Capozzi:2023xie}, cosmic microwave background (CMB) observations \cite{Xu:2024vdn}, and XMM-Newton \cite{Foster:2021ngm}, NuSTAR \cite{Laha:2020ivk}, and INTEGRAL/SPI \cite{Calore:2022pks} limits on the dark-matter lifetime. The XMM-Newton limits of Ref.~\cite{Foster:2021ngm} are given for decays producing a single photon; for the decay into two photons, they are twice as strong. In the mass range $5~\text{keV} \lesssim m_\text{s} \lesssim 10~\text{keV}$, they strengthen the upper bound on the mixing angle to $|\theta| \lesssim 10^{-12}$.

\begin{figure}[htp!]
\centering
\includegraphics[width=.9\textwidth,trim={0pt 1pt 0pt 0pt}, clip]{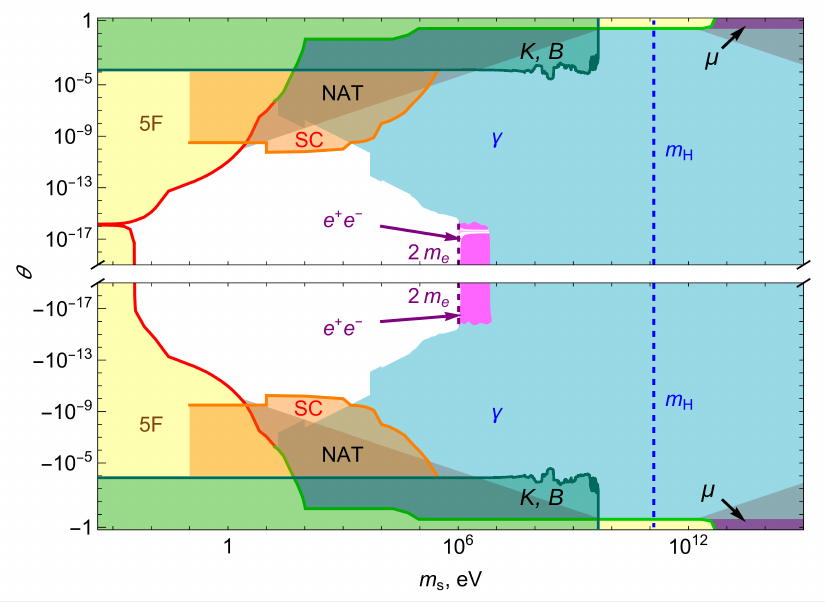}
\caption{Constraints on the parameter space in the $(m_\text{s}, \theta)$ plane, as in Fig.~\ref{fig:indep}, supplemented by the bounds under the condition that the scalaron accounts for the entire dark matter abundance. The additional excluded regions are defined as follows: the pale-blue region ($\gamma$) is excluded by the constraints on the scalaron dark-matter decay $\phi_\text{s} \to 2\gamma$ according to Fig.~\ref{fig:lifetime}; the purple region ($e^+e^-$) is excluded by the constraints on the decay $\phi_\text{s} \to e^+e^-$ (see Sec.~\ref{e+e-} and Fig.~\ref{fig:detail}). \label{fig:total}}
\end{figure}

The combined approximate constraints on the parameter space in which the scalaron constitutes all of the dark matter are shown in Fig.~\ref{fig:total}. They constrain the mixing angle to
\begin{equation} \label{thetalim}
\left| \theta \right| \lesssim 10^{- \left( 9.5\text{$-$}10.25 \right)} \, ,
\end{equation}
and impose an absolute upper bound on the scalaron mass,
\begin{equation}
m_\text{s} \lesssim 6.4~\text{MeV} \, ,
\end{equation}
which is reached only in a narrow strip around $\kappa_\text{s} = 0$ (see Sec.~\ref{e+e-}). The parameter $\xi$ in the allowed parameter region is roughly constrained from above by Eq.~\eqref{x} as $| \xi | \lesssim 10^{28}$. In the narrow region with $\kappa_N = 0$, corresponding to Eq.~\eqref{theta-N}, the scalaron mass is not constrained from below by tests of the inverse-square law, and this parameter can reach values as high as $\xi = M / (v \tan \theta) \approx 8.6 \times 10^{31}$, subject to the fine-tuning required by tests of the equivalence principle (see Sec.~\ref{sec:fifth}).

We emphasise that the obtained constraints are approximate and that a more detailed analysis of the observational data is needed to compare the predictions of our theory with the $\gamma$-ray observations. Such an analysis is beyond the scope of this paper. Nevertheless, the results indicate that, in the scenario where the scalaron constitutes all of the dark matter, both the mixing angle and the scalaron mass are strongly constrained.

\subsection{Constraints from scalaron decays into electron--positron pairs}
\label{e+e-}

This constraint also applies only if a light scalaron constitutes the dark matter. If the scalaron mass exceeds twice the electron mass, the scalaron can decay into an electron--positron pair. Using the coupling in Eq.~\eqref{psicoup-m}, we obtain the tree-level decay width
\begin{equation}\label{Gammaep}
\Gamma_{\phi_\text{s}\, \to\, e^+ e^-} = \frac{m_e^3 \kappa_\text{s}^2}{16 \pi M^2} \frac{\left( r_e^2 - 1 \right)^{3/2}}{r_e^2} \, ,
\end{equation}
where $r_e = m_\text{s} / (2 m_e)$.

If the scalaron constitutes all of the dark matter in the Universe, its parameters can be constrained using observations of the 511~keV emission line from the Galactic Centre \cite{Cembranos:2008gj, Cembranos:2015svp}. This line is consistent with a spectrum produced by electron--positron annihilation. One source of the positrons discussed in the literature is decaying dark matter with a mass in the range $1~\text{MeV} \lesssim m_\text{DM} \lesssim 10~\text{MeV}$, satisfying the relation (see Refs.~\cite{Cembranos:2008gj, Cembranos:2015svp} and references therein)
\begin{equation}\label{mdm}
m_\text{DM} \, \simeq \, \Omega_\text{DM} h_{100}^2\, \Gamma_{\text{DM}\, \to\, e^+ e^-} \cdot \left( \text{0.2$-$4} \right) \times 10^{27}~\text{s MeV} \, ,
\end{equation}
where $h_{100} = H_0 / 100$~km\,s$^{-1}$\,Mpc$^{-1}$, and $\Gamma_{\text{DM}\, \to\, e^+ e^-}$ is the decay rate of a dark-matter particle into an electron--positron pair. The uncertainty in Eq.~\eqref{mdm} reflects uncertainties in the dark-matter halo profile. Applying this relation to our model yields a useful connection between the scalaron mass $m_\text{s}$ and the coupling factor $\kappa_\text{s}$. Using the Planck 2018 value $\Omega_\text{DM} h_{100}^2 = 0.120 \pm 0.001$ \cite{Planck:2018vyg}, together with Eqs.~\eqref{Gammaep} and \eqref{mdm}, we obtain
\begin{equation}\label{mup5}
\left( 10.7\text{$-$}214 \right) \kappa_\text{s}^2 = \frac{r_e^3}{\left(r_e^2 - 1 \right)^{3/2}} \, .
\end{equation}

\begin{figure}[htp!]
\begin{center}
\includegraphics[width=.9\textwidth,trim={0pt 2pt 1pt 0pt}, clip]{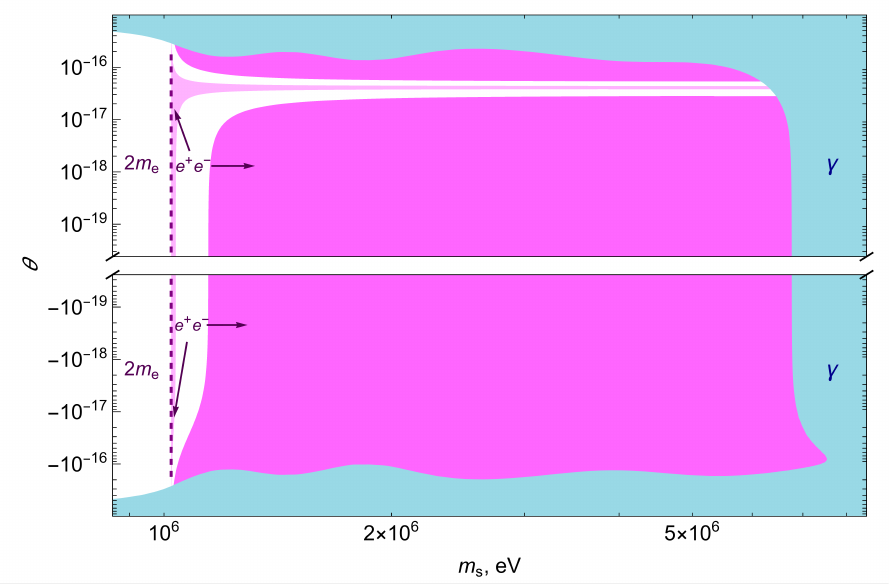}
\caption{Detailed view of the parameter space shown in Fig.~\ref{fig:total}. The vertical dashed purple line marks the kinematic threshold for the decay $\phi_\text{s} \to e^+ e^-$, corresponding to $m_\text{s} = 2m_e$. The right purple-shaded region corresponds to an overproduction of electron--positron pairs, whereas the leftmost light-purple region corresponds to their underproduction. Consequently, if the model is not required to account for the observed $511$~keV emission line from the Galactic Centre, this leftmost light-purple region remains phenomenologically allowed. \label{fig:detail}}
\end{center}
\end{figure}

In Fig.~\ref{fig:detail}, we show this region together with the constraint from $\phi_\text{s} \to 2\gamma$ decay, given by Eq.~\eqref{Gamma}, to illustrate the resulting bound. Requiring scalaron decays to account for the observed $511\text{ keV}$ emission line from the Galactic Centre restricts the scalaron mass to the range
\begin{equation}
1 + 10^{-3} \lesssim \frac{m_\text{s}}{2m_e} \lesssim 6.3 \, ,
\end{equation}
where the upper bound results from the constraint on scalaron decays into photons and is attained only within a narrow range of the mixing angle (see Fig.~\ref{fig:detail}).
Without this requirement, the lower bound is absent, while the upper bound remains unchanged. In both cases, the mixing angle is constrained to be
\begin{equation}
|\theta| \lesssim 3 \times 10^{-16} \, .
\end{equation}

\section{Summary}
\label{sec:summary}

The scalaron--Higgs model specified by the Lagrangian \eqref{Sg} has been widely employed in the literature to describe inflation \cite{Wang:2017fuy, Ema:2017rqn, Gundhi:2018wyz}. In this context, the model parameters are constrained by the requirement $\xi^2 / \lambda + 2 M^2 / m^2 \simeq 2 \times 10^{10}$, which ensures that the predicted primordial power spectrum is consistent with current observations. However, the scalaron degree of freedom in this model can also serve as a dark matter candidate if its mass parameter $m$ lies well below the lower bound $m \gtrsim 10^{-5} M \approx 3 \times 10^{13}$~GeV implied by the inflationary constraint.

In either scenario, the phenomenology of the model \eqref{Sg} has not been studied in sufficient detail, and its parameters remain poorly constrained. The recent paper \cite{GuptaChoudhury:2025uje} made some progress in this direction; however, it did not include the nucleon form factor, the enhanced scalaron couplings to photons and electrons, or the stellar-cooling constraints. In the present paper, we have attempted to address this gap.

In the absence of a nonminimal coupling to the Higgs field, the phenomenology of $R^2$ gravity is well understood \cite{Cembranos:2008gj, Shtanov:2024nmf, Shtanov:2025nue, Shtanov:2026qqx}. The scalaron interacts with the trace of the energy--momentum tensor, which affects its evolution in the early Universe and determines its decay rates into photons and electron--positron pairs. Switching on the nonminimal coupling leads to several qualitative changes. In particular, mass mixing between the scalaron and the Higgs field, characterised by the angle $\theta$, modifies their effective couplings to fermions and photons. The couplings of the Higgs boson to matter fields are modified by the factor \eqref{kappa}, whereas those of the scalaron are modified by the factors \eqref{kappa-s} and \eqref{kappa-N}, which exhibit a strong dependence on $\theta$. These modifications have important consequences for the phenomenology of the model and lead to constraints on its parameters.

For our analysis, we chose the scalaron mass $m_\text{s}$ and the scalaron--Higgs mixing angle $\theta$ as convenient independent parameters. Their physical meaning and properties are discussed in detail in Sec.~\ref{sec:param}, and they are related to the Lagrangian parameters $m$ and $\xi$ in \eqref{Sg} through Eqs.~\eqref{m2}--\eqref{x}.

We first considered constraints that are independent of the cosmological scenario in which the scalaron constitutes dark matter. These arise from Higgs-boson physics studied at the LHC, searches for light scalars in rare decays of $K$ and $B$ mesons, experiments searching for the fifth force (which, in our case, is mediated by the scalaron), and astrophysical processes such as additional stellar cooling. Together with naturalness considerations, these constraints delineate the allowed parameter region shown in Fig.~\ref{fig:indep}. For scalaron masses up to about 4.7~GeV, the meson-decay searches are far more restrictive than the Higgs-boson measurements: they exclude mixing angles above approximately $3 \times 10^{-5}$--$10^{-3}$, depending on the mass, and above $1.5 \times 10^{-4}$ for all masses below a few MeV\@. In the limit $\xi \to 0$ (and hence $\theta \to 0$), only the fifth-force constraint remains, requiring $m_\text{s} = m \gtrsim 3.5$~meV \cite{Lee:2020zjt}. In the limit of large $m$ (and hence also large $m_\text{s}$), the LHC constraint $|\xi| \lesssim 2.7 \times 10^{15}$ updates the upper bound obtained in Ref.~\cite{Atkins:2012yn}, using current data.

The scenario in which a light scalaron accounts for all of the dark matter gives rise to additional astrophysical and cosmological constraints. In this case, scalaron decays can produce a diffuse $\gamma$-ray background and, through energy injection, affect the cosmic microwave background. They can also produce electron--positron pairs, provided the scalaron mass exceeds twice the electron mass \cite{Cembranos:2008gj}. Constraints from observations of the diffuse extragalactic $\gamma$-ray background, X-ray and soft $\gamma$-ray searches for dark-matter decay, the temperature of the intergalactic medium inferred from Lyman-$\alpha$ data, and the CMB are shown by the pale-blue region ($\gamma$) in Fig.~\ref{fig:total}. The absence of an excess in the diffuse $\gamma$-ray background and constraints from observations of the 511~keV emission line from the Galactic Centre exclude the pale-blue and purple-shaded regions, respectively, in Fig.~\ref{fig:total} and its detailed zoom in Fig.~\ref{fig:detail}. Together with the cosmology-independent constraints, these bounds limit the mixing angle to $|\theta| \lesssim 10^{- \left( 9.5\text{$-$}10.25 \right)}$ and, for $m_\text{s} > 2 m_e$, to $|\theta| \lesssim 3 \times 10^{-16}$. The scalaron mass cannot exceed about $6.4$~MeV, a value reached only in a narrow strip around $\kappa_\text{s} = 0$. The parameter $\xi$ in the allowed region is roughly constrained from above by Eq.~\eqref{x} as $| \xi | \lesssim 10^{28}$. In the narrow region with $\kappa_N = 0$, corresponding to Eq.~\eqref{theta-N}, it can reach values as high as $\xi = M / (v \tan \theta) \approx 8.6 \times 10^{31}$, but only with the extreme fine-tuning required by tests of the equivalence principle.

All the constraints derived in this work are approximate, and a more detailed analysis of the observational data will be required to compare the predictions of our theory with $\gamma$-ray observations. Nevertheless, our results indicate that, if the scalaron constitutes all of the dark matter, its mass and the scalaron--Higgs mixing angle are subject to significant mutual restrictions.

An issue that remains to be explored in future work concerns cosmological constraints arising from scalaron production and decay in the early Universe. For sufficiently large scalaron--Higgs mixing angles, scalarons can be produced both in and out of thermal equilibrium, potentially leading to additional constraints on their mass and mixing angle, similar to those obtained for the minimal Higgs-portal scalar \cite{Fradette:2018hhl}. We hope to address this issue in the future.

\acknowledgments

The authors used Claude Opus~5.6 (Anthropic) to search the literature, convert published limits on $K$- and $B$-meson decays into constraints on the mixing angle, prepare parts of the figures, and draft and edit parts of the text. The authors have reviewed and verified all of this material and take full responsibility for the content of the paper. Y.~Shtanov acknowledges funding from the National Academy of Sciences of Ukraine under Project 0126U000353.

 \bibliographystyle{JHEP.bst}
 \bibliography{scalaron.bib}

\providecommand{\href}[2]{#2}\begingroup\raggedright\begin{thebibliography}{10}

\bibitem{Starobinsky:1980te}
A.A.~Starobinsky, \emph{A new type of isotropic cosmological models without
  singularity}, \href{https://doi.org/10.1016/0370-2693(80)90670-X}{\emph{Phys.
  Lett. B} {\bfseries 91} (1980) 99}.

\bibitem{Vilenkin:1985md}
A.~Vilenkin, \emph{Classical and quantum cosmology of the {S}tarobinsky
  inflationary model},
  \href{https://doi.org/10.1103/PhysRevD.32.2511}{\emph{Phys. Rev. D}
  {\bfseries 32} (1985) 2511}.

\bibitem{Sotiriou:2008rp}
T.P.~Sotiriou and V.~Faraoni, \emph{{$f(R)$} theories of gravity},
  \href{https://doi.org/10.1103/RevModPhys.82.451}{\emph{Rev. Mod. Phys.}
  {\bfseries 82} (2010) 451} [\href{https://arxiv.org/abs/0805.1726}{{\ttfamily
  0805.1726}}].

\bibitem{DeFelice:2010aj}
A.~De~Felice and S.~Tsujikawa, \emph{{$f(R)$} theories},
  \href{https://doi.org/10.12942/lrr-2010-3}{\emph{Living Rev. Rel.} {\bfseries
  13} (2010) 3} [\href{https://arxiv.org/abs/1002.4928}{{\ttfamily
  1002.4928}}].

\bibitem{Nojiri:2010wj}
S.~Nojiri and S.D.~Odintsov, \emph{Unified cosmic history in modified gravity:
  {F}rom {$F(R)$} theory to {L}orentz non-invariant models},
  \href{https://doi.org/10.1016/j.physrep.2011.04.001}{\emph{Phys. Rept.}
  {\bfseries 505} (2011) 59} [\href{https://arxiv.org/abs/1011.0544}{{\ttfamily
  1011.0544}}].

\bibitem{Capozziello:2006uv}
S.~Capozziello, V.F.~Cardone and A.~Troisi, \emph{Dark energy and dark matter
  as curvature effects},
  \href{https://doi.org/10.1088/1475-7516/2006/08/001}{\emph{JCAP} {\bfseries
  08} (2006) 001} [\href{https://arxiv.org/abs/astro-ph/0602349}{{\ttfamily
  astro-ph/0602349}}].

\bibitem{Nojiri:2008nt}
S.~Nojiri and S.D.~Odintsov, \emph{Dark energy, inflation and dark matter from
  modified {$F(R)$} gravity}, {\emph{TSPU Bulletin} {\bfseries N8(110)} (2011)
  7} [\href{https://arxiv.org/abs/0807.0685}{{\ttfamily 0807.0685}}].

\bibitem{Cembranos:2008gj}
J.A.R.~Cembranos, \emph{Dark matter from {$R^2$} gravity},
  \href{https://doi.org/10.1103/PhysRevLett.102.141301}{\emph{Phys. Rev. Lett.}
  {\bfseries 102} (2009) 141301}
  [\href{https://arxiv.org/abs/0809.1653}{{\ttfamily 0809.1653}}].

\bibitem{Cembranos:2015svp}
J.A.R.~Cembranos, \emph{Modified gravity and dark matter},
  \href{https://doi.org/10.1088/1742-6596/718/3/032004}{\emph{J. Phys. Conf.
  Ser.} {\bfseries 718} (2016) 032004}
  [\href{https://arxiv.org/abs/1512.08752}{{\ttfamily 1512.08752}}].

\bibitem{Corda:2011aa}
C.~Corda, H.J.~Mosquera~Cuesta and R.~Lorduy~G{\'o}mez, \emph{High-energy
  scalarons in {$R^{2}$} gravity as a model for {D}ark {M}atter in galaxies},
  \href{https://doi.org/10.1016/j.astropartphys.2011.08.009}{\emph{Astropart.
  Phys.} {\bfseries 35} (2012) 362}
  [\href{https://arxiv.org/abs/1105.0147}{{\ttfamily 1105.0147}}].

\bibitem{Katsuragawa:2016yir}
T.~Katsuragawa and S.~Matsuzaki, \emph{Dark matter in modified gravity?},
  \href{https://doi.org/10.1103/PhysRevD.95.044040}{\emph{Phys. Rev. D}
  {\bfseries 95} (2017) 044040}
  [\href{https://arxiv.org/abs/1610.01016}{{\ttfamily 1610.01016}}].

\bibitem{Katsuragawa:2017wge}
T.~Katsuragawa and S.~Matsuzaki, \emph{Cosmic history of chameleonic dark
  matter in {$F(R)$} gravity},
  \href{https://doi.org/10.1103/PhysRevD.97.064037}{\emph{Phys. Rev. D}
  {\bfseries 97} (2018) 064037}
  [\href{https://arxiv.org/abs/1708.08702}{{\ttfamily 1708.08702}}].

\bibitem{Yadav:2018llv}
B.K.~Yadav and M.M.~Verma, \emph{Dark matter as scalaron in {$f(R)$} gravity
  models}, \href{https://doi.org/10.1088/1475-7516/2019/10/052}{\emph{JCAP}
  {\bfseries 10} (2019) 052}
  [\href{https://arxiv.org/abs/1811.03964}{{\ttfamily 1811.03964}}].

\bibitem{Parbin:2020bpp}
N.~Parbin and U.D.~Goswami, \emph{Scalarons mimicking dark matter in the
  {H}u--{S}awicki model of {$f(R)$} gravity},
  \href{https://doi.org/10.1142/S0217732321502655}{\emph{Mod. Phys. Lett. A}
  {\bfseries 36} (2021) 2150265}
  [\href{https://arxiv.org/abs/2007.07480}{{\ttfamily 2007.07480}}].

\bibitem{KumarSharma:2022qdf}
V.~Kumar~Sharma and M.M.~Verma, \emph{Unified {$f(R)$} gravity at local
  scales}, \href{https://doi.org/10.1140/epjc/s10052-022-10329-6}{\emph{Eur.
  Phys. J. C} {\bfseries 82} (2022) 400}
  [\href{https://arxiv.org/abs/2201.01058}{{\ttfamily 2201.01058}}].

\bibitem{Shtanov:2021uif}
Y.~Shtanov, \emph{Light scalaron as dark matter},
  \href{https://doi.org/10.1016/j.physletb.2021.136469}{\emph{Phys. Lett. B}
  {\bfseries 820} (2021) 136469}
  [\href{https://arxiv.org/abs/2105.02662}{{\ttfamily 2105.02662}}].

\bibitem{Shtanov:2022xew}
Y.~Shtanov, \emph{Initial conditions for the scalaron dark matter},
  \href{https://doi.org/10.1088/1475-7516/2022/10/079}{\emph{JCAP} {\bfseries
  10} (2022) 079} [\href{https://arxiv.org/abs/2207.00267}{{\ttfamily
  2207.00267}}].

\bibitem{Shtanov:2024nmf}
Y.~Shtanov, \emph{Scalaron dark matter and the thermal history of the
  universe}, \href{https://doi.org/10.1088/1475-7516/2024/12/028}{\emph{JCAP}
  {\bfseries 12} (2024) 028}
  [\href{https://arxiv.org/abs/2409.05027}{{\ttfamily 2409.05027}}].

\bibitem{Shtanov:2025nue}
Y.~Shtanov and Y.~Sheiko, \emph{Interactions of the scalaron dark matter in {$f
  (R)$} gravity},
  \href{https://doi.org/10.1088/1475-7516/2025/07/033}{\emph{JCAP} {\bfseries
  07} (2025) 033} [\href{https://arxiv.org/abs/2505.00324}{{\ttfamily
  2505.00324}}].

\bibitem{Shtanov:2026qqx}
Y.~Shtanov, \emph{Effective scalaron--photon interaction in {$f (R)$} gravity},
  \href{https://doi.org/10.1007/JHEP08(2026)095}{\emph{JHEP} {\bfseries 08}
  (2026) 095} [\href{https://arxiv.org/abs/2606.09510}{{\ttfamily
  2606.09510}}].

\bibitem{Calmet:2016fsr}
X.~Calmet and I.~Kuntz, \emph{Higgs {S}tarobinsky inflation},
  \href{https://doi.org/10.1140/epjc/s10052-016-4136-3}{\emph{Eur. Phys. J. C}
  {\bfseries 76} (2016) 289}
  [\href{https://arxiv.org/abs/1605.02236}{{\ttfamily 1605.02236}}].

\bibitem{Wang:2017fuy}
Y.-C.~Wang and T.~Wang, \emph{Primordial perturbations generated by {H}iggs
  field and {$R^2$} operator},
  \href{https://doi.org/10.1103/PhysRevD.96.123506}{\emph{Phys. Rev. D}
  {\bfseries 96} (2017) 123506}
  [\href{https://arxiv.org/abs/1701.06636}{{\ttfamily 1701.06636}}].

\bibitem{Ema:2017rqn}
Y.~Ema, \emph{Higgs scalaron mixed inflation},
  \href{https://doi.org/10.1016/j.physletb.2017.04.060}{\emph{Phys. Lett. B}
  {\bfseries 770} (2017) 403}
  [\href{https://arxiv.org/abs/1701.07665}{{\ttfamily 1701.07665}}].

\bibitem{Gundhi:2018wyz}
A.~Gundhi and C.F.~Steinwachs, \emph{Scalaron-{H}iggs inflation},
  \href{https://doi.org/10.1016/j.nuclphysb.2020.114989}{\emph{Nucl. Phys. B}
  {\bfseries 954} (2020) 114989}
  [\href{https://arxiv.org/abs/1810.10546}{{\ttfamily 1810.10546}}].

\bibitem{Ema:2019fdd}
Y.~Ema, \emph{Dynamical emergence of scalaron in {H}iggs inflation},
  \href{https://doi.org/10.1088/1475-7516/2019/09/027}{\emph{JCAP} {\bfseries
  09} (2019) 027} [\href{https://arxiv.org/abs/1907.00993}{{\ttfamily
  1907.00993}}].

\bibitem{GuptaChoudhury:2025uje}
S.~Gupta~Choudhury, K.~Dutta and D.~Ghosh, \emph{Scalaron dark matter dynamics:
  effects of {H}iggs non-minimal coupling to gravity},
  \href{https://doi.org/10.1088/1475-7516/2026/04/055}{\emph{JCAP} {\bfseries
  04} (2026) 055} [\href{https://arxiv.org/abs/2509.21148}{{\ttfamily
  2509.21148}}].

\bibitem{Atkins:2012yn}
M.~Atkins and X.~Calmet, \emph{Bounds on the nonminimal coupling of the {H}iggs
  boson to gravity},
  \href{https://doi.org/10.1103/PhysRevLett.110.051301}{\emph{Phys. Rev. Lett.}
  {\bfseries 110} (2013) 051301}
  [\href{https://arxiv.org/abs/1211.0281}{{\ttfamily 1211.0281}}].

\bibitem{ParticleDataGroup:2026mpi}
{\scshape Particle Data Group} collaboration, \emph{Review of particle
  physics}, \href{https://doi.org/10.1142/s0217751x26300115}{\emph{Int. J. Mod.
  Phys. A} {\bfseries 41} (2026) 2630011}.

\bibitem{Shifman:1979eb}
M.A.~Shifman, A.I.~Vainshtein, M.B.~Voloshin and V.I.~Zakharov,
  \emph{Low-energy theorems for {H}iggs boson couplings to photons},
  {\emph{Sov. J. Nucl. Phys.} {\bfseries 30} (1979) 711}.

\bibitem{Marciano:2011gm}
W.J.~Marciano, C.~Zhang and S.~Willenbrock, \emph{Higgs decay to two photons},
  \href{https://doi.org/10.1103/PhysRevD.85.013002}{\emph{Phys. Rev. D}
  {\bfseries 85} (2012) 013002}
  [\href{https://arxiv.org/abs/1109.5304}{{\ttfamily 1109.5304}}].

\bibitem{Leutwyler:1989tn}
H.~Leutwyler and M.A.~Shifman, \emph{Goldstone bosons generate peculiar
  conformal anomalies},
  \href{https://doi.org/10.1016/0370-2693(89)91730-9}{\emph{Phys. Lett. B}
  {\bfseries 221} (1989) 384}.

\bibitem{Fradette:2018hhl}
A.~Fradette, M.~Pospelov, J.~Pradler and A.~Ritz, \emph{Cosmological beam dump:
  constraints on dark scalars mixed with the {H}iggs boson},
  \href{https://doi.org/10.1103/PhysRevD.99.075004}{\emph{Phys. Rev. D}
  {\bfseries 99} (2019) 075004}
  [\href{https://arxiv.org/abs/1812.07585}{{\ttfamily 1812.07585}}].

\bibitem{Feruglio:2025xvc}
F.~Feruglio, G.~Levati and R.~Ziegler, \emph{On the decay of a light spinless
  particle into two photons},
  \href{https://doi.org/10.1007/JHEP05(2026)307}{\emph{JHEP} {\bfseries 05}
  (2026) 307} [\href{https://arxiv.org/abs/2512.20695}{{\ttfamily
  2512.20695}}].

\bibitem{Cheng:2012qr}
H.-Y.~Cheng and C.-W.~Chiang, \emph{Revisiting scalar and pseudoscalar
  couplings with nucleons},
  \href{https://doi.org/10.1007/JHEP07(2012)009}{\emph{JHEP} {\bfseries 07}
  (2012) 009} [\href{https://arxiv.org/abs/1202.1292}{{\ttfamily 1202.1292}}].

\bibitem{Cheng:2014opa}
H.-Y.~Cheng, \emph{Scalar and pseudoscalar {H}iggs couplings with nucleons},
  \href{https://doi.org/10.1016/j.nuclphysbps.2013.10.073}{\emph{Nucl. Phys. B
  Proc. Suppl.} {\bfseries 246-247} (2014) 109}.

\bibitem{Alekhin:2015byh}
S.~Alekhin et~al., \emph{A facility to search for hidden particles at the {CERN
  SPS}: the {SHiP} physics case},
  \href{https://doi.org/10.1088/0034-4885/79/12/124201}{\emph{Rept. Prog.
  Phys.} {\bfseries 79} (2016) 124201}
  [\href{https://arxiv.org/abs/1504.04855}{{\ttfamily 1504.04855}}].

\bibitem{Lee:2020zjt}
J.G.~Lee, E.G.~Adelberger, T.S.~Cook, S.M.~Fleischer and B.R.~Heckel, \emph{New
  test of the gravitational {$1/r^2$} law at separations down to 52 $\mu$m},
  \href{https://doi.org/10.1103/PhysRevLett.124.101101}{\emph{Phys. Rev. Lett.}
  {\bfseries 124} (2020) 101101}
  [\href{https://arxiv.org/abs/2002.11761}{{\ttfamily 2002.11761}}].

\bibitem{Chen:2014oda}
Y.J.~Chen, W.K.~Tham, D.E.~Krause, D.~Lopez, E.~Fischbach and R.S.~Decca,
  \emph{Stronger limits on hypothetical {Y}ukawa interactions in the 30--8000
  nm range}, \href{https://doi.org/10.1103/PhysRevLett.116.221102}{\emph{Phys.
  Rev. Lett.} {\bfseries 116} (2016) 221102}
  [\href{https://arxiv.org/abs/1410.7267}{{\ttfamily 1410.7267}}].

\bibitem{Murata:2014nra}
J.~Murata and S.~Tanaka, \emph{A review of short-range gravity experiments in
  the {LHC} era},
  \href{https://doi.org/10.1088/0264-9381/32/3/033001}{\emph{Class. Quant.
  Grav.} {\bfseries 32} (2015) 033001}
  [\href{https://arxiv.org/abs/1408.3588}{{\ttfamily 1408.3588}}].

\bibitem{Yamamoto:2023zlu}
Y.~Yamamoto and K.~Yoshioka, \emph{Stellar cooling limits on light scalar boson
  revisited}, \href{https://doi.org/10.1016/j.physletb.2023.138027}{\emph{Phys.
  Lett. B} {\bfseries 843} (2023) 138027}
  [\href{https://arxiv.org/abs/2303.03123}{{\ttfamily 2303.03123}}].

\bibitem{Heo:2024cif}
Y.~Heo, D.-W.~Jung and J.S.~Lee, \emph{Higgs boson precision analysis of the
  full {LHC} run 1 and run 2 data},
  \href{https://doi.org/10.1103/PhysRevD.110.013003}{\emph{Phys. Rev. D}
  {\bfseries 110} (2024) 013003}
  [\href{https://arxiv.org/abs/2402.02822}{{\ttfamily 2402.02822}}].

\bibitem{CMS:2026nuu}
{\scshape ATLAS, CMS} collaboration, \emph{Combination of {ATLAS} and {CMS}
  searches for {H}iggs boson pair production at {$\sqrt{s} = 13$~TeV}},
  \href{https://doi.org/10.1103/27s7-2frt}{\emph{Phys. Rev. Lett.} {\bfseries
  137} (2026) 131803} [\href{https://arxiv.org/abs/2602.23991}{{\ttfamily
  2602.23991}}].

\bibitem{Winkler:2018qyg}
M.W.~Winkler, \emph{Decay and detection of a light scalar boson mixing with the
  {H}iggs boson}, \href{https://doi.org/10.1103/PhysRevD.99.015018}{\emph{Phys.
  Rev. D} {\bfseries 99} (2019) 015018}
  [\href{https://arxiv.org/abs/1809.01876}{{\ttfamily 1809.01876}}].

\bibitem{NA62:2025upx}
{\scshape NA62} collaboration, \emph{Searches for hidden sectors using {$K^+
  \to \pi^+ X$} decays},
  \href{https://doi.org/10.1007/JHEP11(2025)143}{\emph{JHEP} {\bfseries 11}
  (2025) 143} [\href{https://arxiv.org/abs/2507.17286}{{\ttfamily
  2507.17286}}].

\bibitem{BNL-E949:2009dza}
{\scshape BNL-E949} collaboration, \emph{Study of the decay {$K^+ \to \pi^+ \nu
  \bar\nu$} in the momentum region {$140 < P_\pi < 199$~MeV/$c$}},
  \href{https://doi.org/10.1103/PhysRevD.79.092004}{\emph{Phys. Rev. D}
  {\bfseries 79} (2009) 092004}
  [\href{https://arxiv.org/abs/0903.0030}{{\ttfamily 0903.0030}}].

\bibitem{CMS:2026zui}
{\scshape CMS} collaboration, \emph{Search for long-lived particles decaying
  into muons in proton-proton collisions at {$\sqrt{s} = 13.6$~TeV} using data
  scouting}, \href{https://doi.org/10.1007/JHEP11(2026)004}{\emph{JHEP}
  {\bfseries 11} (2026) 004}
  [\href{https://arxiv.org/abs/2606.25840}{{\ttfamily 2606.25840}}].

\bibitem{Gorbunov:2021ccu}
D.~Gorbunov, I.~Krasnov and S.~Suvorov, \emph{Constraints on light scalars from
  {PS191} results},
  \href{https://doi.org/10.1016/j.physletb.2021.136524}{\emph{Phys. Lett. B}
  {\bfseries 820} (2021) 136524}
  [\href{https://arxiv.org/abs/2105.11102}{{\ttfamily 2105.11102}}].

\bibitem{MicroBooNE:2025jkl}
{\scshape MicroBooNE} collaboration, \emph{Search for the production of
  {H}iggs-portal scalar bosons in the {NuMI} beam using the {MicroBooNE}
  detector}, \href{https://doi.org/10.1103/6myb-c3g1}{\emph{Phys. Rev. D}
  {\bfseries 113} (2026) 075007}
  [\href{https://arxiv.org/abs/2501.08052}{{\ttfamily 2501.08052}}].

\bibitem{ICARUS:2024oqb}
{\scshape ICARUS} collaboration, \emph{Search for a hidden sector scalar from
  kaon decay in the di-muon final state at {ICARUS}},
  \href{https://doi.org/10.1103/PhysRevLett.134.151801}{\emph{Phys. Rev. Lett.}
  {\bfseries 134} (2025) 151801}
  [\href{https://arxiv.org/abs/2411.02727}{{\ttfamily 2411.02727}}].

\bibitem{Belle-II:2023ueh}
{\scshape Belle-II} collaboration, \emph{Search for a long-lived spin-0
  mediator in {$b \to s$} transitions at the {Belle II} experiment},
  \href{https://doi.org/10.1103/PhysRevD.108.L111104}{\emph{Phys. Rev. D}
  {\bfseries 108} (2023) L111104}
  [\href{https://arxiv.org/abs/2306.02830}{{\ttfamily 2306.02830}}].

\bibitem{NA62:2025yzs}
{\scshape NA62} collaboration, \emph{Search for hadronic decays of
  feebly-interacting particles at {NA62}},
  \href{https://doi.org/10.1140/epjc/s10052-025-14133-w}{\emph{Eur. Phys. J. C}
  {\bfseries 85} (2025) 571}
  [\href{https://arxiv.org/abs/2502.04241}{{\ttfamily 2502.04241}}].

\bibitem{LHCb:2015nkv}
{\scshape LHCb} collaboration, \emph{Search for hidden-sector bosons in {$B^0
  \to K^{*0} \mu^+ \mu^-$} decays},
  \href{https://doi.org/10.1103/PhysRevLett.115.161802}{\emph{Phys. Rev. Lett.}
  {\bfseries 115} (2015) 161802}
  [\href{https://arxiv.org/abs/1508.04094}{{\ttfamily 1508.04094}}].

\bibitem{LHCb:2016awg}
{\scshape LHCb} collaboration, \emph{Search for long-lived scalar particles in
  {$B^+ \to K^+ \chi (\mu^+\mu^-)$} decays},
  \href{https://doi.org/10.1103/PhysRevD.95.071101}{\emph{Phys. Rev. D}
  {\bfseries 95} (2017) 071101}
  [\href{https://arxiv.org/abs/1612.07818}{{\ttfamily 1612.07818}}].

\bibitem{BaBar:2015jvu}
{\scshape BaBar} collaboration, \emph{Search for long-lived particles in {$e^+
  e^-$} collisions},
  \href{https://doi.org/10.1103/PhysRevLett.114.171801}{\emph{Phys. Rev. Lett.}
  {\bfseries 114} (2015) 171801}
  [\href{https://arxiv.org/abs/1502.02580}{{\ttfamily 1502.02580}}].

\bibitem{CMS:2021sch}
{\scshape CMS} collaboration, \emph{Search for long-lived particles decaying
  into muon pairs in proton-proton collisions at {$\sqrt{s} = 13$~TeV}
  collected with a dedicated high-rate data stream},
  \href{https://doi.org/10.1007/JHEP04(2022)062}{\emph{JHEP} {\bfseries 04}
  (2022) 062} [\href{https://arxiv.org/abs/2112.13769}{{\ttfamily
  2112.13769}}].

\bibitem{Lanfranchi:2020crw}
G.~Lanfranchi, M.~Pospelov and P.~Schuster, \emph{The search for feebly
  interacting particles},
  \href{https://doi.org/10.1146/annurev-nucl-102419-055056}{\emph{Ann. Rev.
  Nucl. Part. Sci.} {\bfseries 71} (2021) 279}
  [\href{https://arxiv.org/abs/2011.02157}{{\ttfamily 2011.02157}}].

\bibitem{Gupta:2026dnd}
P.K.~Gupta and L.~Sagunski, \emph{Gravitational-wave constraints on {$R^2$}
  gravity},  \href{https://arxiv.org/abs/2611.06902}{{\ttfamily 2611.06902}}.

\bibitem{MICROSCOPE:2022doy}
{\scshape MICROSCOPE} collaboration, \emph{{MICROSCOPE} mission: Final results
  of the test of the equivalence principle},
  \href{https://doi.org/10.1103/PhysRevLett.129.121102}{\emph{Phys. Rev. Lett.}
  {\bfseries 129} (2022) 121102}
  [\href{https://arxiv.org/abs/2209.15487}{{\ttfamily 2209.15487}}].

\bibitem{Damour:2010rp}
T.~Damour and J.F.~Donoghue, \emph{Equivalence principle violations and
  couplings of a light dilaton},
  \href{https://doi.org/10.1103/PhysRevD.82.084033}{\emph{Phys. Rev. D}
  {\bfseries 82} (2010) 084033}
  [\href{https://arxiv.org/abs/1007.2792}{{\ttfamily 1007.2792}}].

\bibitem{Ajello:2011zi}
M.~Ajello et~al., \emph{The luminosity function of {F}ermi-detected
  flat-spectrum radio quasars},
  \href{https://doi.org/10.1088/0004-637X/751/2/108}{\emph{Astrophys. J.}
  {\bfseries 751} (2012) 108}
  [\href{https://arxiv.org/abs/1110.3787}{{\ttfamily 1110.3787}}].

\bibitem{Capozzi:2023xie}
F.~Capozzi, R.Z.~Ferreira, L.~Lopez-Honorez and O.~Mena, \emph{{CMB} and
  {L}yman-$\alpha$ constraints on dark matter decays to photons},
  \href{https://doi.org/10.1088/1475-7516/2023/06/060}{\emph{JCAP} {\bfseries
  06} (2023) 060} [\href{https://arxiv.org/abs/2303.07426}{{\ttfamily
  2303.07426}}].

\bibitem{Xu:2024vdn}
C.~Xu, W.~Qin and T.R.~Slatyer, \emph{{CMB} limits on decaying dark matter
  beyond the ionization threshold},
  \href{https://doi.org/10.1103/PhysRevD.110.123529}{\emph{Phys. Rev. D}
  {\bfseries 110} (2024) 123529}
  [\href{https://arxiv.org/abs/2408.13305}{{\ttfamily 2408.13305}}].

\bibitem{Calore:2022pks}
F.~Calore, A.~Dekker, P.D.~Serpico and T.~Siegert, \emph{Constraints on light
  decaying dark matter candidates from 16~yr of {INTEGRAL/SPI} observations},
  \href{https://doi.org/10.1093/mnras/stad457}{\emph{Mon. Not. Roy. Astron.
  Soc.} {\bfseries 520} (2023) 4167}
  [\href{https://arxiv.org/abs/2209.06299}{{\ttfamily 2209.06299}}].

\bibitem{Ng:2019gch}
K.C.Y.~Ng, B.M.~Roach, K.~Perez, J.F.~Beacom, S.~Horiuchi, R.~Krivonos et~al.,
  \emph{New constraints on sterile neutrino dark matter from {NuSTAR M31}
  observations}, \href{https://doi.org/10.1103/PhysRevD.99.083005}{\emph{Phys.
  Rev. D} {\bfseries 99} (2019) 083005}
  [\href{https://arxiv.org/abs/1901.01262}{{\ttfamily 1901.01262}}].

\bibitem{Laha:2020ivk}
R.~Laha, J.B.~Mu{\~n}oz and T.R.~Slatyer, \emph{{\sl INTEGRAL} constraints on
  primordial black holes and particle dark matter},
  \href{https://doi.org/10.1103/PhysRevD.101.123514}{\emph{Phys. Rev. D}
  {\bfseries 101} (2020) 123514}
  [\href{https://arxiv.org/abs/2004.00627}{{\ttfamily 2004.00627}}].

\bibitem{Foster:2021ngm}
J.W.~Foster, M.~Kongsore, C.~Dessert, Y.~Park, N.L.~Rodd, K.~Cranmer et~al.,
  \emph{Deep search for decaying dark matter with {XMM-Newton} blank-sky
  observations},
  \href{https://doi.org/10.1103/PhysRevLett.127.051101}{\emph{Phys. Rev. Lett.}
  {\bfseries 127} (2021) 051101}
  [\href{https://arxiv.org/abs/2102.02207}{{\ttfamily 2102.02207}}].

\bibitem{Planck:2018vyg}
{\scshape Planck} collaboration, \emph{Planck 2018 results. {VI}.
  {C}osmological parameters},
  \href{https://doi.org/10.1051/0004-6361/201833910}{\emph{Astron. Astrophys.}
  {\bfseries 641} (2020) A6}
  [\href{https://arxiv.org/abs/1807.06209}{{\ttfamily 1807.06209}}].

\end{thebibliography}\endgroup

\end{document}